\documentclass[11pt,a4paper]{article}
\usepackage[utf8]{inputenc}
\usepackage[T1]{fontenc}
\usepackage{lmodern,microtype}
\usepackage[margin=24mm,top=25mm,bottom=25mm,headheight=15pt]{geometry}
\usepackage{amsmath,amssymb,amsthm,booktabs,xcolor,graphicx,fancyhdr}
\usepackage{caption}
\definecolor{jspblue}{HTML}{075a64}
\usepackage[colorlinks,urlcolor=jspblue,linkcolor=jspblue,citecolor=jspblue]{hyperref}

\newtheorem{theorem}{Theorem}
\newtheorem{corollary}{Corollary}
\newtheorem{proposition}{Proposition}
\newtheorem{lemma}{Lemma}
\theoremstyle{remark}
\newtheorem{remark}{Remark}

\newcommand{\E}{\mathbb E}
\newcommand{\Prb}{\mathbb P}
\newcommand{\HH}{\mathcal H}
\newcommand{\para}[1]{\par\smallskip\textbf{#1.}\enspace}

\hypersetup{pdfauthor={Frédéric Lechenault},pdfsubject={Statistical Mechanics and Disordered Systems},pdftitle={How coalescence arrests pressure growth in a random energy ensemble}}
\begin{document}

\begin{center}
{\LARGE\bfseries How coalescence arrests pressure growth\\[3pt] in a random energy ensemble\par}
\bigskip
{\large\bfseries Fr\'ed\'eric Lechenault\par}
\smallskip
{\small\itshape Laboratoire de Physique de l'\'Ecole Normale Sup\'erieure, ENS, Universit\'e PSL, CNRS,\\
Sorbonne Universit\'e, Universit\'e Paris Cit\'e, 24 rue Lhomond, F-75005 Paris, France\par}
\smallskip
{\small E-mail: \href{mailto:frederic.lechenault@phys.ens.fr}{\texttt{frederic.lechenault@phys.ens.fr}}\par}
\end{center}

\begin{abstract}\noindent
How much pressure can an extra block of disorder generate after trajectories have begun to merge? We compare two ensembles with exactly the same initial degeneracies and single-trajectory score distributions. In one, independent coin tosses drive each distinct initial class. In the other, the shortened $3x+1$ map reads the same binary digits on every trajectory. At fixed positive inverse temperature the annealed pressure grows linearly with the horizon ratio, the independent quenched pressure grows as its square root, and the shared-disorder pressure gains asymptotically nothing between any two fixed horizons beyond a sufficient scale.
 
We determine unconditionally the limiting multiplicity spectrum and the three-regime one-step replica-symmetry-breaking (1-RSB) pressure of the independent model. The singular point $m_*$ of the spectrum also selects the weight in a Lyapunov bound balancing the entropy cost of atypical trajectories against geometric contraction. This bound forces the number of surviving affine classes to become subexponential in~$L$ by $\gamma=\tau_{\mathrm{ext}}\simeq 27.89$. Beyond this horizon, finite-size pressure differences between any two fixed horizons vanish as $L$ grows, and the instantaneous Gibbs parity becomes fully polarized in time average.

For every fixed inverse temperature $\beta>0$, we give an explicit continuous sufficient horizon $\gamma_{\mathrm{sep}}(\beta)$ for strict separation from the independent REM, which approaches $\gamma_c=\log 3/\log(4/3)\simeq 3.82$ as $\beta\downarrow 0$.

\end{abstract}

\section{What does an extra block of disorder buy?}
Imagine recording the energies of a large family of paths. Before observing any energies, group together paths whose future responses to every input coincide. Preserve these multiplicities in a second experiment, but give each group a separate sequence of random signs. Even the annealed partition sum cannot distinguish the experiments. The difference appears when we average its logarithm.

Here $h(p)=-p\log p-(1-p)\log(1-p)$ is binary entropy in nats. Write $c=h(p_*)=p_*\log 3$ for the value at the unique crossing in $(1/2,1)$. The table describes fixed $\beta>0$ with the large-depth limit taken first. The independent classes retain their original identities throughout the experiment.

\begin{center}
\begin{tabular}{@{}ll@{}}\toprule
Pressure per initial bit & Effect of long observation at fixed $\beta>0$\\\midrule
Annealed, either experiment & Linear growth with slope $\log\cosh\beta$\\
Independent classes & Leading term $\beta\sqrt{2c\gamma}$\\
Common input & Vanishing gain between fixed late horizons\\\bottomrule
\end{tabular}
\end{center}
Here $\gamma$ is the number of observed bits per initial bit. We first send the initial depth $L$ to infinity at fixed horizons. For the last row we compare two horizons above $27.89$ before taking this limit. No limiting value of the arithmetic pressure is needed. The reason is that an exponentially large set of labels can represent only a subexponential number of distinct futures. The exponent that locates a singularity of the initial multiplicity spectrum will also bound how long those futures can remain numerous.

\begin{figure}[!htbp]\centering
\includegraphics[width=.98\linewidth]{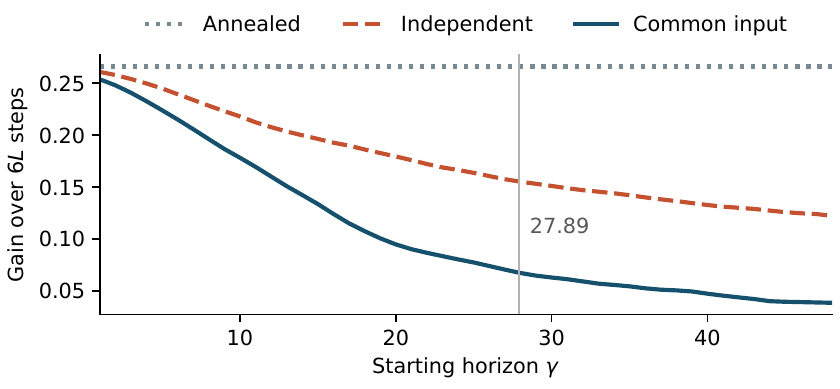}
\caption{Pressure gain per initial bit between $\gamma$ and $\gamma+6$ at $L=16$, $\beta=.30$. Each curve subtracts the two pressures at the indicated horizons. The vertical line marks the sufficient asymptotic bound. The two simulated curves show differences of sample means over 384 realizations at each horizon. The data illustrate the comparison at one size.}\label{fig:opening}
\end{figure}
\subsection{The common input and the independent control}
Since Derrida's introduction of the Random Energy Model (REM)~\cite{Derrida1981}, its hierarchical generalization (GREM)~\cite{Derrida1985}, and directed polymers on disordered trees~\cite{DerridaSpohn1988,CometsShigaYoshida2003}, comparing a correlated path ensemble against an independent reference ensemble with identical single-path marginal laws has served as the canonical probe of whether path correlations alter quenched thermodynamics. On a standard Cayley tree, trajectories share a common trunk in the \emph{past} and branch forward into the \emph{future}: two paths remain correlated until their branching vertex and accumulate independent increments thereafter.

In this paper, we investigate an explicit deterministic disordered system derived from the affine $3x+1$ map~\cite{Lagarias1985} whose coalescence graph reverses the branching geometry. This is a geometric analogy: the shared disorder also correlates distinct branches before they merge, so the model is not a stochastic time reversal of a GREM or an independently weighted branching tree. Consider the shortened Syracuse transformation $T(x)=(3^e x+e)/2$ on $\mathbb N$, where $e=x\bmod 2$ (so $T(x)=x/2$ if $x$ is even, $T(x)=(3x+1)/2$ if $x$ is odd, and $T(0)=0$). To build a statistical-mechanical ensemble out of integers without number-theoretic jargon, split the binary representation of any starting integer $x\ge 0$ at bit~$L$:
\begin{equation}\label{eq:binary_split}
 x = 2^L J + r, \qquad r \in \{0,1,\ldots,2^L-1\},\quad J \ge 0.
\end{equation}
Here $r = x\bmod 2^L$ (called a \emph{residue modulo~$2^L$}) simply consists of the \textbf{$L$~least-significant binary bits} of~$x$ and labels the \textbf{$2^L$~microstates} (configurations) of our system, much like an $L$-spin Ising register; the quotient $J=\lfloor x/2^L\rfloor$ encodes the higher-order binary bits and will act as the \textbf{shared quenched external disorder}. Because each odd step $(3x+1)/2=x+\lfloor x/2\rfloor+1$ is a shifted binary addition with carry propagation---an operation that can be embedded statically into Ising spin-glass Hamiltonians~\cite{MichelRogierLechenault2025}---iterating~$T$ turns this binary register into a coalescing dynamical ensemble. Because each application of~$T$ divides by~$2$ only once, the upper block $2^L J$ remains divisible by $2^{L-t}$ (hence even) throughout the first $L$~steps $0\le t<L$: \emph{the first $L$~parity bits $w(r)\in\{0,1\}^L$ of $x=2^L J+r$ therefore depend solely on the microstate~$r$ and not at all on the disorder~$J$}. Denoting by $K_r$ the Hamming weight of $w(r)$ (number of odd steps among the first~$L$) and $b_r=T^L(r)$, step-by-step affine composition yields, after the $L$~bits of~$r$ have been consumed,
\begin{equation}\label{eq:affine}
 T^L(2^L J + r) = 3^{K_r} J + b_r \qquad (\forall J\ge 0).
\end{equation}
Moreover, the map $r\mapsto w(r)$ is a one-to-one bijection between $\{0,\ldots,2^L-1\}$ and $\{0,1\}^L$~\cite{BernsteinLagarias1996}: adding $2^j$ leaves the first $j$~parities unchanged and shifts the $j$-th iterate by a power of~$3$ (which is odd), thereby flipping the $(j+1)$-st parity bit. Distinct microstates~$r$, however, can land on the exact same affine pair $\mu=(K_r,b_r)$: their trajectories have \emph{already coalesced} by step~$L$ for every realization of~$J$. For instance, already at $L=3$ ($x=8J+r$, $r\in\{0,\ldots,7\}$), the two microstates $r=4$ ($8J+4\to 4J+2\to 2J+1\to 3J+2$, parity word \texttt{001}) and $r=5$ ($8J+5\to 12J+8\to 6J+4\to 3J+2$, parity word \texttt{100}) follow distinct initial paths yet merge identically onto $3J+2$ for all~$J$, forming a single degenerate level $\mu=(K=1,b=2)$ of multiplicity $g_\mu=2$. Grouping all $2^L$ microstates into such affine classes $\mu=(K,b)$ of deterministic multiplicities $g_\mu=\#\{r : (K_r,b_r)=\mu\}$ ($\sum_\mu g_\mu=2^L$) yields at $t=0$ (step~$L$) an effective population of $N_{\mathrm{tot}}(L)$ distinct branches pre-weighted by~$g_\mu$.

\para{Common binary disorder vs.\ multiplicity-matched REM control}
Fix an observation horizon $M\ge 1$ ($M=\lfloor\gamma L\rfloor$ with aspect ratio $\gamma>0$) and draw $J$ uniformly from $\{0,\ldots,2^M-1\}$, so that the next $M$~binary bits of~$x$ act as a common quenched disorder field driving all branches from step~$L$ to step $L+M$. Assigning the Ising parity spin $\sigma(y)=2(y\bmod 2)-1\in\{-1,+1\}$ to each step, class $\mu=(K,b)$ accumulates over $M$~steps the action (negative energy)
\begin{equation}\label{eq:model}
 S_\mu(J) = \sum_{t=0}^{M-1} \sigma\!\big(T^t(3^K J + b)\big),\qquad
 Z(J) = \sum_\mu g_\mu e^{\beta S_\mu(J)},\qquad
 \phi_L^{\mathrm{arith}}(\beta,\gamma) = \frac{1}{L}\E_J\log Z(J).
\end{equation}
A simple arithmetic property makes this ensemble directly comparable to Derrida's REM: because $3^K$ is odd (it shares no factor~$2$ with~$2^M$), two distinct disorder integers $J\neq J'$ in $\{0,\ldots,2^M-1\}$ can never satisfy $3^K(J-J')\equiv 0\pmod{2^M}$. Thus $J\mapsto (3^K J+b)\bmod 2^M$ is a one-to-one permutation of $\{0,\ldots,2^M-1\}$: as $J$ is drawn uniformly, the entry state $(3^K J+b)\bmod 2^M$ is also uniform, and by the depth-$M$ parity bijection, \emph{each single-branch marginal score $S_\mu(J)$ has the exact distribution of a sum of $M$~independent fair Rademacher signs $\pm 1$}.

We therefore define the multiplicity-matched independent REM control by keeping the exact deterministic multiplicity list $(g_\mu)$ while replacing $S_\mu(J)$ with independent sums $S_\mu^{\mathrm{ind}}=\sum_{t=0}^{M-1}\xi_{\mu,t}$ of i.i.d.\ fair Rademacher signs drawn independently for each class~$\mu$, with quenched pressure $\phi_L^{\mathrm{ind}}(\beta,\gamma)=L^{-1}\E\log Z^{\mathrm{ind}}$. Both ensembles share the exact same annealed pressure:
\begin{equation}\label{eq:annealed}
 \phi_{a,L}(\beta,\gamma) := \frac{1}{L}\log\E Z = \log 2 + \frac{M}{L}\log\cosh\beta \xrightarrow{M/L\to\gamma} \phi_a(\beta,\gamma) := \log 2 + \gamma\log\cosh\beta .
\end{equation}

This question concerns finite windows of an ensemble. It does not address convergence to one for any particular initial integer. Related studies treat denominator-weighted histories~\cite{Sharma2026}, fixed shifts~\cite{PetojevicTamura2026} and tilted arithmetic measures~\cite{Leen2026}. Our comparison holds the entire initial multiplicity list fixed.

\para{Central mechanism, the dual role of $m_*$, and proved vs.\ conjectured regimes}
The results below require no conjectural arithmetic input. Their central mechanism is that contraction compresses the set of possible future trajectories, while rare parity histories reduce the number of branches that can resist this compression. Once only $e^{o(L)}$ distinct affine futures survive, the expected maximum of their centered scores over any further fixed multiple of $L$ steps is $o(L)$. The extra quenched pressure therefore vanishes. Theorem~\ref{thm:extinction} makes this mechanism precise.

A heuristic scale calculation helps distinguish the bulk and extremal horizons. A branch with odd-step density~$p$ has initial intercept bounded by $3^{pL}$ and geometric multiplier $3^p/2$ per subsequent step. Ignoring fluctuations and the carry term, this scale contracts to order one when $p<\log 2/\log 3\simeq 0.6309$ at the rescaled horizon
\begin{equation}\label{eq:tau_p}
 \tau(p) := \frac{p\log 3}{\log 2 - p\log 3} .
\end{equation}
Evaluating~\eqref{eq:tau_p} at the typical density $p=1/2$ and at the extremal saddle density $p=p_*\simeq 0.6091$ (where binary parity entropy balances Archimedean growth, $h(p_*)=p_*\log 3=:c\simeq 0.6692$) identifies two useful scales. The link between the static spectrum and the dynamical bound is expressed by the exponent
\[
 m_* := \frac{\log 3}{\log 3 + \log\frac{p_*}{1-p_*}} \simeq 0.712413,
\]
which plays a \textbf{dual static--dynamical role}: statically, $m_*$ selects the non-analytic second-order branch point of the $3$-adic multiplicity spectrum $\Psi(m)$ governing ground-state freezing in the independent REM (Proposition~\ref{prop:psi} and Theorem~\ref{thm:REM}); dynamically, the exact same $m_*$ provides the unique convex Lyapunov weighting $\Lambda_j=m_* m_j+(1-m_*)w_j$ that optimally balances entropic rarefaction against Archimedean contraction across every parity density $p\in[0,1]$ in the extinction proof (Theorem~\ref{thm:extinction}). Table~\ref{tab:status} summarizes the proved theorems alongside the remaining conjectures at fixed $\beta>0$:
\begin{enumerate}
\item \textbf{Independent REM scaling in $\Theta(\sqrt{\gamma})$.} Combining our multiplicative Markov-chain Parseval--Dirichlet analysis on $(\mathbb Z/3^n\mathbb Z)^\times$ with a self-contained verification of Leen's $3$-adic Shannon entropy limit $n^{-1}\HH_1(X_n)\to\min\{\log 3,h(p)/p\}$~\cite{Leen2026} (Theorem~\ref{thm:3adic}), we establish the multiplicity spectrum $\Psi(m)$ and the three-regime 1-RSB REM pressure limit $\lim_{L\to\infty}\phi_L^{\mathrm{ind}}(\beta,\gamma)=P(\beta,\gamma)\sim\beta\sqrt{2c\gamma}$ (Theorem~\ref{thm:REM}).
\item \textbf{Typical pairs and pressure separation.} Two independent uniform residues driven by the same disorder remain exponentially far apart throughout any fixed horizon $\gamma<\gamma_c=\log3/\log(4/3)$ with exponentially high probability (Proposition~\ref{prop:pair_scale}). The conjecture that $\phi_L^{\rm arith}$ approaches $P$ throughout this interval concerns a different sampling rule, since the pressure favors high scores. Tilting the microstate bundle under the annealed measure yields $\limsup_{L\to\infty}\phi_L^{\mathrm{arith}}(\beta,\gamma)<\phi_a(\beta,\gamma)$ for $\gamma>\gamma_{\mathrm{HT}}(\beta)$ with $\gamma_{\mathrm{HT}}(\beta)\downarrow\gamma_c$ as $\beta\downarrow 0$ (Theorem~\ref{thm:HT_sep}). Combining Theorems~\ref{thm:HT_sep}, \ref{thm:sep}, and~\ref{thm:extinction} produces an explicit continuous curve $\gamma_{\mathrm{sep}}(\beta)$ above which strict separation $\limsup_L\phi_L^{\mathrm{arith}}(\beta,\gamma)<P(\beta,\gamma)$ holds at every $\beta>0$ (Corollary~\ref{cor:sep_curve}).
\item \textbf{Extremal extinction cone up to $\tau_{\mathrm{ext}} = \tau(p_*) = \frac{c}{\log 2 - c} \simeq 27.8887$, asymptotic difference saturation, and Gibbs polarization.} In Theorem~\ref{thm:extinction}, the $m_*$-weighted $K$-stage Lyapunov recursion proves that exponential orbit complexity is bounded above by the linear cone $\frac{1}{L}\log U_{\lfloor\tau L\rfloor}(J)\le\max\{0,c-\tau(\log 2-c)\}+o_{\Prb}(1)$, vanishing by $\tau_{\mathrm{ext}}$ (without claiming a matching lower bound or exact linear decay on $(\gamma_c,\tau_{\mathrm{ext}})$). For all $\gamma\ge\tau_{\mathrm{ext}}$, finite-size pressure differences exhibit asymptotic saturation, $\lim_{L\to\infty}[\phi_L^{\mathrm{arith}}(\beta,\gamma)-\phi_L^{\mathrm{arith}}(\beta,\tau_{\mathrm{ext}})]=0$, which forces full time-averaged polarization of instantaneous Gibbs parities (Corollary~\ref{cor:polarization}) and distinguishes three large-horizon behaviors at every $\beta>0$: linear annealed growth, square-root growth of the limiting independent pressure, and saturation of arithmetic pressure differences.
\end{enumerate}

\begin{table}[!htbp]
\centering\footnotesize\setlength{\tabcolsep}{2.4pt}
\begin{tabular}{@{}lll@{}}\toprule
Statement at fixed $\beta>0$ & Scaling / regime & Mathematical status\\\midrule
Annealed pressure $\phi_a=\log 2+\gamma\log\cosh\beta$ & $\Theta(\gamma)$ ($\gamma^1$ class) & Exact by marginals\\
Independent REM $\lim_L\phi_L^{\mathrm{ind}}=P(\beta,\gamma)$ & $\Theta(\sqrt{\gamma})$ ($\gamma^{1/2}$ class) & Proved (Thms.~\ref{thm:3adic}--\ref{thm:REM})\\
Cone $L^{-1}\log\widetilde U_{\lfloor\tau L\rfloor}\le[c-\tau(\log 2-c)]_++o_{\Prb}(1)$ & $0$ for $\tau\ge\tau_{\mathrm{ext}}\simeq 27.89$ & Proved upper bound (Thm.~\ref{thm:extinction}(1))\\
Saturation $\lim_L[\phi_L^{\mathrm{arith}}(\beta,\gamma)-\phi_L^{\mathrm{arith}}(\beta,\tau_{\mathrm{ext}})]=0$ & Saturation ($\gamma^0$) & Proved (Thm.~\ref{thm:extinction}(2))\\
Gibbs polarization $N^{-1}\sum_{t=M_1}^{M_2-1}\E[A_t^2]\to 1$ & $\tau_{\mathrm{ext}}\le\gamma_1<\gamma_2$ & Proved (Cor.~\ref{cor:polarization})\\
Unified gap $\limsup_L\phi_L^{\mathrm{arith}}<\lim_L\phi_L^{\mathrm{ind}}$ & $\gamma>\gamma_{\mathrm{sep}}(\beta)$ ($\to\gamma_c$) & Proved (Cor.~\ref{cor:sep_curve})\\
Exact extinction threshold and slope on $(\gamma_c,\tau_{\mathrm{ext}})$ & Intermediate window & Open (upper cone only)\\
Uniform collision at $\beta=0$ & Onset above $\gamma_c$ & Proposition~\ref{prop:pair_scale} and~\cite{Pair,Gibbs}\\ 
Equality with the limiting REM pressure & $\gamma\le\log3/(2\log2)$ & Short windows in~\cite{Gibbs}, see below\\
Equality throughout the subcritical interval & $0<\gamma<\gamma_c$ & Conjecture, data at $\gamma=2$\\\bottomrule
\end{tabular}
\caption{\small\itshape Scope and mathematical status, with the uniform collision row evaluated at $\beta=0$ and all pressure comparisons at fixed $\beta>0$. The limit $L\to\infty$ is taken at each fixed horizon; $\gamma^0$ denotes saturation of pressure differences, not an asserted arithmetic thermodynamic limit or a finite-size bound.}
\label{tab:status}
\end{table}

\section{\texorpdfstring{$3$}{3}-Adic Geometry of Multiplicities and the Quadratic \texorpdfstring{$L^2$}{L2} Barrier}\label{sec:3adic}

Let $h(p)=-p\log p-(1-p)\log(1-p)$ denote binary Shannon entropy in nats, $s(p)=\min\{h(p),p\log 3\}$, and $\psi_L(m)=L^{-1}\log\sum_\mu g_\mu^m$ the multiplicity moment spectrum for $m\ge 0$ (with $0^0=0$, so $N_{\mathrm{tot}}(L)=e^{L\psi_L(0)}$ counts nonempty affine classes). For a residue $r$ of weight $K_r=k$, let $1\le S_1<\cdots<S_k\le L$ denote the positions of the~$1$s in $w(r)$ read backward from the end ($S_l=L+1-t_{k+1-l}$ if odd steps occur at $1\le t_1<\cdots<t_k\le L$). Expanding $T^L(r)$ yields the exact identity
\begin{equation}\label{eq:b_formula}
 b_r = \frac{3^k r}{2^L} + \sum_{j=1}^k 3^{j-1} 2^{-S_j} .
\end{equation}

\begin{lemma}[Optimal sector multiplicity bound]\label{lem:Nk}
For every $0\le r<2^L$ with $K_r=k\ge 1$, the intercept $b_r=T^L(r)$ is an integer satisfying $1\le b_r\le 3^k-1$ and $b_r\not\equiv 0\pmod 3$. Hence the number $N_k$ of affine classes in sector $K=k$ satisfies
\begin{equation}\label{eq:Nk_bound}
 N_k \le \min\!\left\{\binom{L}{k},\; 2\cdot 3^{k-1}\right\} \quad (k\ge 1),\qquad N_0=1.
\end{equation}
\end{lemma}

\begin{proof}
We first check by induction on $t\in\{0,\ldots,L\}$ that $T^t(r)\le 2^{L-t}3^{K_t}-1$, where $K_t$ counts odd steps among the first~$t$. This holds at $t=0$. If $x=T^t(r)\le M_t-1$ with $M_t=2^{L-t}3^{K_t}$ even ($t<L$), then $T(x)=x/2\le M_t/2-1$ when $x$ is even (so $x\le M_t-2$), and $T(x)=(3x+1)/2\le (3M_t-2)/2=\frac32 M_t-1$ when $x$ is odd. At $t=L$, $0\le b_r\le 3^k-1$. Moreover, right after any odd step, $(3x+1)/2\equiv 2\not\equiv 0\pmod 3$, and subsequent divisions by~$2$ preserve non-divisibility by~$3$, ruling out all $3^{k-1}$ multiples of~$3$ in $\{0,\ldots,3^k-1\}$.
\end{proof}

Why do powers of~$3$ govern the distribution of the intercepts~$b_r$? Notice in~\eqref{eq:b_formula} that $2^L b_r = 3^k r + \sum_{j=1}^k 3^{j-1}2^{L-S_j}$, so the first term $3^k r$ is divisible by~$3^k$: \emph{the first $n\le k$ base-$3$ digits of~$b_r$ (its remainder modulo~$3^n$) are therefore controlled solely by the carry sum}. Specifically, since $2$ and~$3^n$ are coprime, division by~$2$ makes exact sense modulo~$3^n$ via the modular inverse $2^{-1}\equiv (3^n+1)/2\pmod{3^n}$ (the unique residue class whose double is $1\bmod 3^n$). Under Bernoulli$(p)$ sampling of $w(r)$ ($0<p<1$), extend the reversed word by independent Bernoulli$(p)$ bits. Waiting times to successive ones, including the first waiting time from the right boundary, are then i.i.d.\ geometric variables $\Prb(G_i=g)=p(1-p)^{g-1}$ ($g\ge 1$). Setting $U_j=G_1+\cdots+G_j$, reducing the carry sum of~\eqref{eq:b_formula} modulo~$3^n$ defines a random variable $X_n\in\{0,\ldots,3^n-1\}$ and its projective limit $X_\infty$ in the space of $3$-adic integers~$\mathbb Z_3$:
\begin{equation}\label{eq:Xn}
 X_n = \sum_{j=1}^n 3^{j-1} 2^{-U_j} \bmod 3^n,\qquad
 X_\infty = \sum_{j=1}^\infty 3^{j-1} 2^{-U_j} \in \mathbb Z_3 .
\end{equation}
For readers outside number theory, $\mathbb Z_3$ is simply the \textbf{ternary ultrametric tree} of infinite base-$3$ expansions read from least-significant digit to most-significant digit (a familiar hierarchical space in spin-glass theory): a depth-$n$ node is a residue modulo~$3^n$, and the $3$-adic distance $|x-y|_3 := 3^{-v_3(x-y)}$ measures how deep two points agree in this tree, $v_3(\Delta)$ denoting the largest exponent $v$ with $3^v\mid\Delta$ for $\Delta\ne0$, and $v_3(0)=+\infty$ (so two integers are ``$3$-adically close'' when their difference is divisible by a large power of~$3$). The law $\mu_p$ of $X_\infty$ is the unique stationary self-similar measure of the affine iterated function system $f_g(x)=2^{-g}(1+3x)$ on $\mathbb Z_3$ with weights $p(1-p)^{g-1}$, each map pushing points one level deeper down the ternary tree ($|f_g(x)-f_g(y)|_3=\frac13|x-y|_3$). Hochman's inverse entropy theory for finite self-similar systems on the real line~\cite{Hochman2014} provides conceptual background for relating entropy loss to close cylinder images. Its hypotheses do not directly cover the present countable $3$-adic system. Here the next lemma gives rational injectivity and a separation estimate depending on the total gap length~$M$. It yields exponential separation in~$n$ on sets with $M=O(n)$; the proof of Theorem~\ref{thm:3adic}(4) below handles the complementary tail explicitly and establishes the entropy limit directly.

\begin{lemma}[Rational injectivity and exponential $3$-adic separation]\label{lem:sep}
The map $(U_1<\cdots<U_n)\mapsto X(U)=\sum_{j=1}^n 3^{j-1}2^{-U_j}\in\mathbb Q$ is strictly injective. Furthermore, for any distinct tuples satisfying $\max(U_n,U'_n)\le M$, their $3$-adic distance obeys
\begin{equation}\label{eq:3adic_sep}
 \big|X(U)-X(U')\big|_3 > 2^{-(M-n)} 3^{-n}.
\end{equation}
\end{lemma}

\begin{proof}
If $U\neq U'$, let $j_*\in\{1,\ldots,n\}$ be the largest index where $U_{j_*}\neq U'_{j_*}$, say $U_{j_*}>U'_{j_*}$. Canceling terms $j>j_*$ and multiplying $X(U)=X(U')$ by $2^{U_{j_*}}$ would yield $3^{j_*-1}+\sum_{j<j_*}3^{j-1}2^{U_{j_*}-U_j}=\sum_{j\le j_*}3^{j-1}2^{U_{j_*}-U'_j}$, which is impossible since the left-hand side is odd whereas the right-hand side is even. For $M=\max(U_n,U'_n)$, the distinct positive integers $A(U)=2^M X(U)$ satisfy $0<A(U)\le 2^M\sum_{j=1}^n 3^{j-1}2^{-j}<2^{M-n}3^n$, so $\Delta=|A(U)-A(U')|$ obeys $1\le 3^{v_3(\Delta)}\le\Delta<2^{M-n}3^n$, giving $|X(U)-X(U')|_3=3^{-v_3(\Delta)}>2^{-(M-n)}3^{-n}$.
\end{proof}

We now analyze the Shannon entropy $\HH_1(X_n)=-\sum_x\Prb(X_n=x)\log\Prb(X_n=x)$ and quadratic R\'enyi (collision) entropy $\HH_2(X_n)=-\log\sum_x\Prb(X_n=x)^2$. Let $(\mathbb Z/3^m\mathbb Z)^\times$ denote the set of the $\varphi_m=2\cdot 3^{m-1}$ integers in $\{1,\ldots,3^m-1\}$ not divisible by~$3$ (precisely the allowed bins of Lemma~\ref{lem:Nk}). A classical elementary fact is that~$2$ is a \emph{primitive root} modulo~$3^m$, meaning that the powers $2^0,2^1,\ldots,2^{\varphi_m-1}\bmod 3^m$ visit every single non-multiple of~$3$ once before cycling back to~$1$. Parametrizing any $y\in(\mathbb Z/3^m\mathbb Z)^\times$ by its discrete base-$2$ angle $r\in\{0,\ldots,\varphi_m-1\}$ ($y\equiv 2^r\bmod 3^m$) therefore turns modular multiplication by $2^{-G_m}$ into an \emph{ordinary 1D cyclic shift} $r\mapsto (r-G_m)\bmod\varphi_m$ on a ring of $\varphi_m$~sites, diagonalized by the standard discrete Fourier modes $\chi_k(2^r)=e^{2\pi i kr/\varphi_m}$ ($0\le k<\varphi_m$).

\begin{theorem}[Multiplicative chain on $(\mathbb Z/3^n\mathbb Z)^\times$, $L^2$ barrier, and exact Shannon limit]\label{thm:3adic}
For every $p\in(0,1)$ and every $n\ge 1$:
\begin{enumerate}
\item \emph{(Exact multiplicative Markov chain).} $X_n$ has the exact same distribution as the $n$-th iterate $Y_n$ of the Markov chain on $(\mathbb Z/3^m\mathbb Z)^\times$ ($\varphi_m=2\cdot 3^{m-1}$), started at $Y_0=0$ and evolving via
\begin{equation}\label{eq:Ym}
 Y_m = 2^{-G_m}(1 + 3 Y_{m-1}) \bmod 3^m \qquad (1\le m\le n).
\end{equation}
\item \emph{(Parseval--Dirichlet shell identity and exponential collision decay).} Setting $I_m=\sum_y\Prb(Y_m=y)^2$ ($I_0=1$) and $\chi_k(2^r)=e^{2\pi i kr/\varphi_m}$, one has for all $m\ge 2$:
\begin{equation}\label{eq:parseval}
 \varphi_m I_m = \sum_{k=0}^{3^{m-1}-1} F_p\!\left(\sin^2\frac{\pi k}{\varphi_m}\right)\big|\E[\chi_k(1+3Y_{m-1})]\big|^2,
\end{equation}
with folded Poisson kernel $F_p(s)=p^2/[p^2+4(1-p)s]+p^2/[p^2+4(1-p)(1-s)]$ and, for $0\le r\le m-2$, the exact shell identity $\sum_{k:\,3^r\parallel k}|\E[\chi_k(1+3Y_{m-1})]|^2 = 3^{m-1-r}I_{m-1-r}-3^{m-2-r}I_{m-2-r}$ (summing over Fourier indices $k\in\{0,\ldots,3^{m-1}-1\}$ divisible by~$3^r$ but not~$3^{r+1}$). Consequently,
\begin{equation}\label{eq:PD_lower}
 \liminf_{n\to\infty}\frac{\HH_1(X_n)}{n} \ge \liminf_{n\to\infty}\frac{\HH_2(X_n)}{n} \ge g_{\mathrm{PD}}(p) := \log\!\left(\frac{2}{1+\big(\frac{p}{2-p}\big)^2}\right) > 0,
\end{equation}
which entails the sector collision bound $\sum_{\mu:K_\mu=k}g_\mu^2\le e^{2Lh(p)-k g_{\mathrm{PD}}(p)}\le O(L)\binom{L}{k}^2 e^{-k g_{\mathrm{PD}}(p)}$ ($0<k<L$, $p=k/L$) and exponential decay of global class collisions:
\begin{equation}\label{eq:g2_decay}
 \sum_\mu \left(\frac{g_\mu}{2^L}\right)^2 \le (L+1) e^{-\alpha_0 L},\qquad
 \alpha_0 = \min_{0\le r\le 1}\!\big\{2\log 2 - 2h(r) + r\,g_{\mathrm{PD}}(r)\big\} \simeq 0.28551.
\end{equation}
\item \emph{(Universal quadratic $L^2$ ceiling).} For all $n\ge 1$ and $p\in(0,1)$,
\begin{equation}\label{eq:L2_ceiling}
 \frac{\HH_2(X_n)}{n} \le \min\!\left\{\log 3,\; \log\frac{2-p}{p}\right\},
\end{equation}
which drops strictly below $\log 3$ as soon as $p>1/2$.
\item \emph{(Exact $3$-adic Shannon entropy limit, after Leen~\cite{Leen2026}).} For every $p\in(0,1)$,
\begin{equation}\label{eq:H}
 \lim_{n\to\infty}\frac{\HH_1(X_n)}{n} = \min\!\left\{\log 3,\;\frac{h(p)}{p}\right\} .
\end{equation}
\end{enumerate}
\end{theorem}

\begin{proof}
(1)~Unrolling~\eqref{eq:Ym} and reversing the i.i.d.\ vector $(G_n,\ldots,G_1)$ into $(G_1,\ldots,G_n)$ gives $Y_n=\sum_{j=1}^n 3^{j-1}2^{-(G_1+\cdots+G_j)}\bmod 3^n=X_n$. Since $1+3Y_{m-1}\equiv 1\pmod 3$, $Y_m\in(\mathbb Z/3^m\mathbb Z)^\times$, which is cyclic of order $\varphi_m=2\cdot 3^{m-1}$ with generator~$2$ for every $m\ge 1$.

(2)~In the character basis $\chi_k$ ($0\le k<\varphi_m$), independent multiplication by $2^{-G_m}$ diagonalizes as $\E[\chi_k(Y_m)]=\widehat w_m(k)\E[\chi_k(1+3Y_{m-1})]$ with $|\widehat w_m(k)|^2=p^2/[p^2+4(1-p)\sin^2(\pi k/\varphi_m)]$. Because $2\equiv -1\pmod 3$, the subgroup $H_m=1+3\mathbb Z/3^m\mathbb Z$ of order $3^{m-1}=\varphi_m/2$ consists of even powers of~$2$, so $\chi_{k+3^{m-1}}=\chi_k$ on~$H_m$. Pairing $k$ with $k+3^{m-1}$ in Parseval's identity $\varphi_m I_m=\sum_{k=0}^{\varphi_m-1}|\E[\chi_k(Y_m)]|^2$ yields~\eqref{eq:parseval}. Since $\{\chi_k|_{H_m}\}_{0\le k<3^{m-1}}$ are the characters of~$H_m$ and $y\mapsto 1+3y\bmod 3^m$ is injective modulo~$3^{m-1}$, Parseval on~$H_m$ gives $\sum_{k=0}^{3^{m-1}-1}|\E[\chi_k(1+3Y_{m-1})]|^2=3^{m-1}I_{m-1}$ (and $3^{m-1-r}I_{m-1-r}$ when summing over multiples of~$3^r$). By convexity on $[0,1]$, $F_p(s)\le F_p(0)=1+(p/(2-p))^2$, hence $2\cdot 3^{m-1}I_m\le F_p(0)\,3^{m-1}I_{m-1}$, i.e., $I_m\le\frac12 F_p(0)I_{m-1}=e^{-g_{\mathrm{PD}}(p)}I_{m-1}$ for all $m\ge 2$. At $m=1$, $Y_1=2^{-G_1}\bmod 3$ takes values $2$ and~$1$ with probabilities $(2-p)^{-1}$ and $(1-p)(2-p)^{-1}$, so $I_1(p)=[1+(1-p)^2]/(2-p)^2=\frac12 F_p(0)=e^{-g_{\mathrm{PD}}(p)}$ identically; hence $I_k(p)\le e^{-k g_{\mathrm{PD}}(p)}$ holds with prefactor~$1$ for every $k\ge 1$, proving~\eqref{eq:PD_lower}. Next, work directly in each sector $0<k<L$ without truncation: set $p=k/L$, draw two independent $\mathrm{Bernoulli}(p)^{\otimes L}$ words $W,W'$ extended backward by independent $\mathrm{Bernoulli}(p)$ sequences, and define $E_k=\{C(W)=C(W'),\,K(W)=K(W')=k\}$. Each weight-$k$ word in $\{0,1\}^L$ has probability $p^k(1-p)^{L-k}=e^{-Lh(p)}$, while by~\eqref{eq:b_formula} equality of affine classes in sector~$k$ implies identical reductions $X_k=X'_k$ modulo~$3^k$. Consequently,
\[
 e^{-2Lh(p)}\sum_{\mu:K_\mu=k}g_\mu^2 = \Prb_p(E_k) \le I_k(p) \le e^{-k g_{\mathrm{PD}}(p)} .
\]
Stirling's formula $\binom{L}{k}^2\asymp [2\pi L p(1-p)]^{-1}e^{2Lh(p)}$ yields the sector bound up to an $O(L)$ polynomial factor. Adding the two extreme sectors $k\in\{0,L\}$ ($g_\mu=1$, each contributing $4^{-L}\le\frac12 e^{-\alpha_0 L}$) gives $\sum_\mu(g_\mu/2^L)^2\le (L+1)e^{-\alpha_0 L}$, proving~\eqref{eq:g2_decay}.

(3)~For two independent copies $G,G'$, the collision event $\{X_n=X'_n\}$ contains the diagonal $\{G_i=G'_i,\,\forall i\le n\}$ of probability $(\sum_{g\ge 1}p^2(1-p)^{2(g-1)})^n=(p/(2-p))^n$, so $I_n\ge\max\{\varphi_n^{-1},(p/(2-p))^n\}$, proving~\eqref{eq:L2_ceiling}.

(4)~For the entropy limit established by Leen~\cite{Leen2026}, we give a self-contained argument in four steps. Throughout this proof, residues at different depths are coupled as reductions of the same $X_\infty$.

\emph{Entropy increments.} Set $H_j=\HH_1(X_j)$, $H_0=0$, and $d_j=\log 3-(H_j-H_{j-1})\ge0$. The decomposition
$X_\infty=2^{-G_1}(1+3\widetilde X_\infty)$, with $\widetilde X_\infty$ an independent copy of $X_\infty$, gives $\HH_1(X_j\mid G_1)=H_{j-1}$: for each fixed gap, the affine map injects residues modulo $3^{j-1}$ into residues modulo $3^j$. Consequently,
\[
 d_j=\log 3-\frac{h(p)}p+\HH_1(G_1\mid X_j).
\]
Since the observations $X_j$ are nested, $d_j$ decreases to a limit $d_\infty\ge\max\{0,\log 3-h(p)/p\}$. Here $H_n\le n\min\{\log 3,h(p)/p\}$ follows both from the residue count and from the encoding by the first $n$ gaps. Moreover,
\[
 0\le H_{n+r}-H_n-H_r
 =\sum_{j=1}^r(d_j-d_{n+j})
 \le\sum_{j=1}^r(d_j-d_\infty)=o(r),
\]
uniformly in $n$ as $r\to\infty$. To prove the claimed limit, it therefore suffices to rule out the simultaneous inequalities
\[
 d_\infty>0,\qquad \eta:=\frac{h(p)}p-\log 3+d_\infty>0.
\]
Assume them for a contradiction.

\emph{Conditional digit convolution.} Given $U_n=l$, write
\[
 X_\infty=Y+Z,\qquad
 Y=\sum_{j=1}^n3^{j-1}2^{-U_j},\qquad
 Z=3^n2^{-l}X'_\infty,
\]
where $X'_\infty$ is formed from the subsequent gaps. The variables $Y,Z$ are independent conditional on $U_n=l$, and $Z\equiv0\pmod{3^n}$. For $k>n$, let $a_{k,l}$ be the law of the $k$-th ternary digit of $Y$ conditional on $Y\bmod3^{k-1}$ and $U_n=l$, and define $b_{k,l}$ similarly for $Z$. These are random probability vectors determined by the respective lower residues. Conditioning on both lower residues fixes the carry into the $k$-th digit and preserves conditional independence. The digit of $Y+Z$ thus has law $a_{k,l}*b_{k,l}$ up to a cyclic translation. By the chain rule and the fact that conditioning reduces entropy,
\[
 \HH_1(X_{n+r}\mid U_n=l)
 \ge \HH_1(Y\bmod3^n\mid U_n=l)
 +\sum_{k=n+1}^{n+r}\E[\HH_1(a_{k,l}*b_{k,l})\mid U_n=l].
\]
Multiplication by the $3$-adic unit $2^{-l}$ permutes residues at every depth. Its entropy increments therefore equal those of $X'_\infty$, so
\[
 \E[\HH_1(b_{k,l})\mid U_n=l]=H_{k-n}-H_{k-n-1}=\log 3-d_{k-n}.
\]
For probability vectors $a,b$ on $\mathbb Z/3\mathbb Z$, strong concavity of entropy and Parseval's identity give
\[
 \HH_1(a*b)-\HH_1(b)
 \ge \frac12\sum_xa(x)\|\tau_x b-a*b\|_2^2
 =\frac12|\widehat b(1)|^2(1-\|a\|_2^2).
\]
Since $\log 3-\HH_1(b)\le\chi^2(b\|\mathrm{Unif})=2|\widehat b(1)|^2$, it follows that
\[
 \HH_1(a*b)\ge\HH_1(b)+\frac14(1-\|a\|_2^2)(\log 3-\HH_1(b)).
\]
Set
\[
 e_l:=\sum_{k=n+1}^{n+r}\E[\HH_1(a_{k,l})\mid U_n=l],\qquad
 t_{k,l}:=\E[1-\|a_{k,l}\|_2^2\mid U_n=l].
\]
The random vectors $a_{k,l}$ and $b_{k,l}$ are independent conditional on $U_n=l$. Thus the averaged gain is at least $\frac14d_\infty\sum_k t_{k,l}$. Fano's inequality gives $\HH_1(a)\le\psi(1-\|a\|_2^2)$, where $\psi(t)=h(t)+t\log2$ is increasing and concave on $[0,2/3]$. Jensen's inequality, first over digits and then over $l$, yields
\[
 \sum_k t_{k,l}\ge r\psi^{-1}(e_l/r),\qquad
 \E_l\sum_k t_{k,l}\ge r\psi^{-1}(\E_l[e_l]/r).
\]
Using $Y\bmod3^n=X_n$, the conditioning cost is at most $\HH_1(U_n)$; hence
\[
 H_{n+r}-H_n-H_r
 \ge \frac14d_\infty r\psi^{-1}(\E_l[e_l]/r)-\HH_1(U_n).
\]

\emph{Decoding on typical gap lengths.} Choose
\[
 l_{\max}=n/p+n^{2/3},\qquad
 r=\left\lceil(l_{\max}-n)\log_3 2\right\rceil+1\asymp n.
\]
For $l\le l_{\max}$, the integer $2^lY$ satisfies
$0<2^lY<2^{l-n}3^n\le3^{n+r}$. Knowing $l$ and $Y\bmod3^{n+r}$ therefore recovers $2^lY$ as an ordinary integer, and Lemma~\ref{lem:sep} recovers the first $n$ gaps uniquely. By the digit chain rule,
\[
 e_l=\HH_1(Y\bmod3^{n+r}\mid U_n=l)-\HH_1(Y\bmod3^n\mid U_n=l).
\]
On $l\le l_{\max}$, the first term equals $\HH_1(G_1,\ldots,G_n\mid U_n=l)$. On the complementary event, this gap entropy is at most $l\log2$, since the positive compositions of $l$ into $n$ parts number $\binom{l-1}{n-1}\le2^l$. The geometric gaps have exponential moments near the origin, so a moderate-deviation bound gives
\[
 \E[U_n\mathbf1_{\{U_n>l_{\max}\}}]=o(1),\qquad
 \HH_1(U_n)=O(\log n).
\]
The latter estimate also follows from the maximum-entropy bound for a nonnegative integer variable of mean $n/p$. Since $e_l\ge0$, averaging the preceding decoding bound and discarding the tail gives
\begin{align*}
 \E_l[e_l]
 &\ge \HH_1(G_1,\ldots,G_n\mid U_n)-H_n-o(1)\\
 &=n\frac{h(p)}p-\HH_1(U_n)-H_n-o(1)\\
 &\ge n\eta-O(\log n),
\end{align*}
where $H_n\le n(\log3-d_\infty)$ was used in the last line.

\emph{Contradiction.} Since $r\asymp n$ and $\eta>0$, the ratio $\E_l[e_l]/r$ stays bounded away from zero. The convolution gain consequently implies $H_{n+r}-H_n-H_r\ge\kappa_0r$ for some $\kappa_0>0$ and all sufficiently large $n$. This contradicts the uniform $o(r)$ upper bound. Thus $d_\infty=\max\{0,\log3-h(p)/p\}$, and averaging the entropy increments proves~\eqref{eq:H}.
\end{proof}

\begin{figure}[tbp]
\centering
\includegraphics[width=\linewidth]{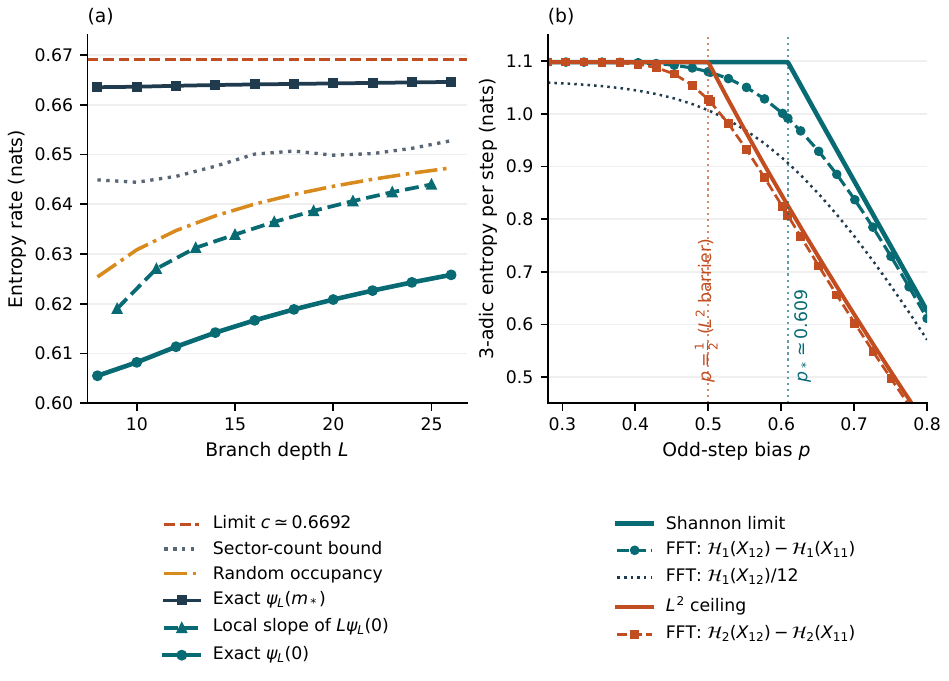}
\caption{(a)~Exact convergence of $\psi_L(0)$ and $\psi_L(m_*)$ up to $L=26$ ($6.71\times 10^7$ residues), compared against the sharp sector bound~\eqref{eq:Nk_bound} and independent random occupancy of $2\cdot 3^{k-1}$ bins. (b)~Shannon ($\HH_1$) and R\'enyi ($\HH_2$) entropies of $X_n$ at $n=12$, obtained without Monte Carlo by floating-point cyclic FFT evaluation of the exact finite-state transfer operator on $(\mathbb Z/3^m\mathbb Z)^\times$, illustrating the $L^2$ ceiling break at $p=1/2$ and the exact Shannon limit~\eqref{eq:H}}
\label{fig:3adic}
\end{figure}

Theorem~\ref{thm:3adic}(3)--(4) pinpoints why second-moment Fourier techniques hit a wall at $p=1/2$ whereas Shannon entropy continues at $\log 3$ up to~$p_*$~(Figure~\ref{fig:3adic}b). On the $L^2$ side, the angular average of the folded Poisson kernel in~\eqref{eq:parseval} equals $\frac{2}{\pi}\int_0^{\pi/2}F_p(\sin^2\theta)\,d\theta = \frac{2p}{2-p}$; moreover, the diagonal event that two independent gap sequences agree coordinate by coordinate has probability $(\sum_{g\ge 1}p^2(1-p)^{2g-2})^n=(p/(2-p))^n$, so it follows that $n^{-1}\HH_2(X_n)\le\log\frac{2-p}{p}$, strictly below $\log 3$ for $p>1/2$. At $p=1/2$ this diagonal bound gives equality of the two comparison exponents and cannot decide square integrability. For related density questions see~\cite{Tao2022,Leen2026}. Our entropy calculation uses no absolute-continuity hypothesis.

On the $L^1$/Shannon side, while $|\mathrm{supp}(X_n)|\le\varphi_n=2\cdot 3^{n-1}$ imposes a finite-$n$ boundary offset $\log 3 - n^{-1}\HH_1(X_n)\ge n^{-1}\log(3/2)\simeq 0.0312$ at $n=13$, the incremental Shannon entropy $\HH_1(X_n)-\HH_1(X_{n-1})$ removes this constant (within $1.1\times 10^{-4}$ of $\log 3$ at $p=0.35$ and $1.6\times 10^{-2}$ at $p=1/2$ by $n=13$) and converges by monotonicity of the increments and their Ces\`aro limit~\eqref{eq:H} to $\min\{\log 3,h(p)/p\}$, breaking at the unique root $p_*\simeq 0.609090$ of $h(p)=p\log 3$. Define $c:=p_*\log 3=h(p_*)\simeq 0.669154$, $m_*:=\log 3/[\log 3+\log(p_*/(1-p_*))]\simeq 0.712413$, and
\begin{equation}\label{eq:Psi}
 \Psi(m) := \max_{0\le p\le 1}\big\{m h(p) + (1-m) s(p)\big\} =
 \begin{cases}
 c & 0\le m\le m_*,\\
 m\log\!\big(1 + 3^{(1-m)/m}\big) & m_*\le m\le 1 .
 \end{cases}
\end{equation}
Crucially for Theorem~\ref{thm:extinction}, strict concavity of $p\mapsto m_* h(p)+(1-m_*)p\log 3$ on $[0,1]$ and stationarity at~$p_*$ yield the global Lyapunov inequality across the \emph{entire} interval $[0,1]$ (including $p>p_*$):
\begin{equation}\label{eq:lyap_id}
 \forall p\in[0,1],\qquad m_* h(p) + (1-m_*) p\log 3 \le c, \quad\text{with equality if and only if } p=p_* .
\end{equation}

\begin{proposition}[Asymptotic multiplicity spectrum]\label{prop:psi}
For every $m\in[0,1]$, $\psi_L(m)$ converges to $\Psi(m)$ as $L\to\infty$. The limit is $C^1$ on $(0,1)$, with a jump in its second derivative at~$m_*$. In particular,
\[
 \lim_{L\to\infty}\frac{1}{L}\log N_{\mathrm{tot}}(L)=c\simeq0.669154.
\]
\end{proposition}

\begin{proof}
\emph{Upper bound.} For $0\le m\le 1$, H\"older's inequality $\sum_{K_\mu=k}g_\mu^m\le N_k^{1-m}\binom{L}{k}^m$ together with~\eqref{eq:Nk_bound} and $\binom{L}{k}\le e^{Lh(k/L)}$ gives $\limsup\psi_L(m)\le\max_{0\le p\le 1}\{mh(p)+(1-m)s(p)\}=\Psi(m)$ (attained on $[0,p_*]$ at $p_m=(1+3^{1-1/m})^{-1}\in[1/2,p_*]$ for $m\ge m_*$ and at~$p_*$ for $m\le m_*$).

\emph{Lower bound.} Fix $p\in[1/2,p_*]$ and $\epsilon\in(0,p)$. Draw $W\sim\mathrm{Bernoulli}(p)^{\otimes L}$ with affine class $C=(K,b)$, coupled backward to an infinite i.i.d.\ Bernoulli$(p)$ sequence. For $n(L)=\lfloor(p-\epsilon)L\rfloor$, on the $C$-measurable event $\{K\ge n(L)\}$,~\eqref{eq:b_formula} gives $b\bmod 3^{n(L)}=X_{n(L)}$, so $\HH_1(X_{n(L)}\mid C)\le\Prb(K<n(L))\,n(L)\log 3$ with $\Prb(K<n(L))\le e^{-2\epsilon^2 L}$. Letting $L\to\infty$ at fixed $(p,\epsilon)$ and then $\epsilon\downarrow 0$ yields $\liminf L^{-1}\HH_1(C)\ge p\log 3=s(p)$ by Theorem~\ref{thm:3adic}(4). Since $W$ given $C=\mu$ is uniform on the $g_\mu$ elements of~$\mu$, $Lh(p)=\HH_1(W)=\HH_1(C)+\E_p[\log g_C]$, and Gibbs' variational inequality gives $L\psi_L(m)\ge \HH_1(C)+m\E_p[\log g_C]=mLh(p)+(1-m)\HH_1(C)$; maximizing over $p\in[1/2,p_*]$ matches $\Psi(m)$.
\end{proof}

\section{Thermodynamics of the Multiplicity-Matched REM}

\begin{figure}[tbp]
\centering
\includegraphics[width=\linewidth]{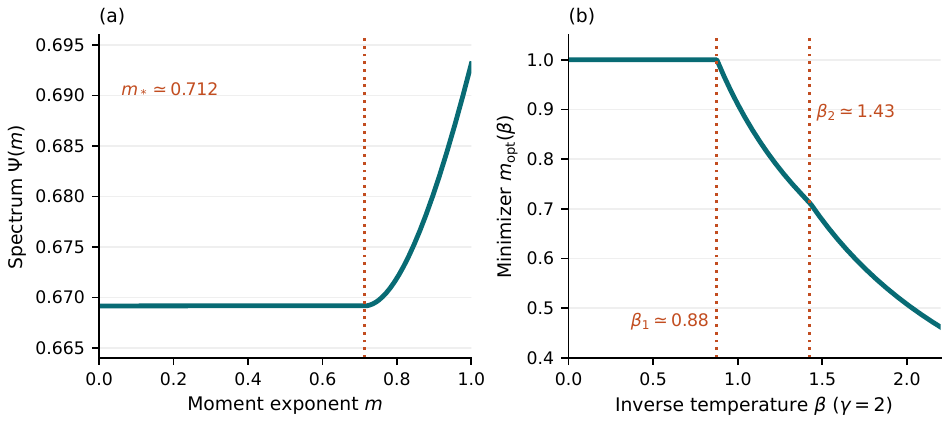}
\caption{(a)~Asymptotic multiplicity spectrum $\Psi(m)$ of~\eqref{eq:Psi}, showing the second-order transition at $m_*\simeq 0.7124$. (b)~Variational minimizer $m_{\mathrm{opt}}(\beta)$ of~\eqref{eq:P_beta} at $\gamma=2$ across the two phase thresholds $\beta_1\simeq 0.8768$ and $\beta_2\simeq 1.4264$}
\label{fig:spectre}
\end{figure}

\begin{theorem}[REM limit and three-regime 1-RSB pressure diagram]\label{thm:REM}
For $\beta\ge 0$ and $\gamma>0$, define the Derrida variational functional
\begin{equation}\label{eq:P_beta}
 P(\beta,\gamma) := \inf_{0<m\le 1}\frac{\Psi(m) + \gamma\log\cosh(m\beta)}{m} .
\end{equation}
\begin{enumerate}
\item \emph{(Universal upper bound).} Both ensembles satisfy $\limsup_{L\to\infty}\phi_L^{\mathrm{arith}}(\beta,\gamma)\le P(\beta,\gamma)$ and $\limsup_{L\to\infty}\phi_L^{\mathrm{ind}}(\beta,\gamma)\le P(\beta,\gamma)$.
\item \emph{(Exact REM limit and three-regime 1-RSB pressure diagram).} For all $\beta\ge 0$ and $\gamma>0$, $\lim_{L\to\infty}\phi_L^{\mathrm{ind}}(\beta,\gamma)=P(\beta,\gamma)$, which strictly increases with~$\gamma$ for every $\beta>0$ and obeys $P(\beta,\gamma)\sim_{\gamma\to\infty}\beta\sqrt{2c\gamma}$. Since $D(u)=u\tanh u-\log\cosh u$ increases strictly from~$0$ to $\log 2$ as $u\to\infty$, let $\beta_1(\gamma)$ solve $\gamma D(\beta_1)=\frac12\log 3$ for $\gamma>\frac{\log 3}{2\log 2}\simeq 0.7925$ ($\beta_1(\gamma):=+\infty$ otherwise), and let $\beta_2(\gamma)=u_0(\gamma)/m_*$ with $\gamma D(u_0)=c$ for $\gamma>\frac{c}{\log 2}\simeq 0.9654$ ($\beta_2(\gamma):=+\infty$ otherwise). With empty phases whenever their lower threshold is $+\infty$, the minimizer $m_{\mathrm{opt}}(\beta,\gamma)$ separates up to three regimes~(Figure~\ref{fig:spectre}):
\begin{itemize}
\item $0\le\beta\le\beta_1(\gamma)$ ($\beta<\infty$): $m_{\mathrm{opt}}=1$ and $P(\beta,\gamma)=\log 2+\gamma\log\cosh\beta$ (paramagnetic annealed phase; $\beta_1(2)\simeq 0.87684$);
\item $\beta_1(\gamma)<\beta<\beta_2(\gamma)$: $m_{\mathrm{opt}}(\beta,\gamma)\in(m_*,1)$ decreases continuously, with partial condensation onto exponentially large classes $L^{-1}\log g_\mu\to\Psi'(m_{\mathrm{opt}})$ in probability for a Gibbs draw in the independent ensemble ($\beta_2(2)\simeq 1.42638$);
\item $\beta\ge\beta_2(\gamma)$ ($\beta_2(\gamma)<\infty$): $m_{\mathrm{opt}}(\beta,\gamma)=u_0(\gamma)/\beta\le m_*$ ($u_0(2)\simeq 1.01617$), and the pressure freezes into the linear ground-state law $P(\beta,\gamma)=[\gamma\tanh u_0(\gamma)]\,\beta$ carried by subexponential classes $g_\mu=e^{o(L)}$.
\end{itemize}
\end{enumerate}
\end{theorem}

\begin{proof}
(1)~By Jensen's inequality and $(\sum_\mu x_\mu)^m\le\sum_\mu x_\mu^m$ for $0<m\le 1$, $\E\log Z\le m^{-1}\log\E[Z^m]\le m^{-1}[\log\sum_\mu g_\mu^m+M\log\cosh(m\beta)]$, and Proposition~\ref{prop:psi} concludes.

(2)~Define the selected class entropy $\Sigma(m):=\Psi(m)-m\Psi'(m)$ on $(0,1]$ (with left derivative at $m=1$), so $\Sigma(m)=c$ for $0<m\le m_*$ and $\Sigma(m)=\log 3/(1+3^{1-1/m})$ for $m_*<m\le 1$. For any $m\in(0,1)$, continuous differentiability of~$\Psi$ in Proposition~\ref{prop:psi} and bilateral Chernoff bounds under the $g_\mu^m$-tilted measure yield at least $e^{L(\Sigma(m)-m\delta-o(1))}$ classes with $|L^{-1}\log g_\mu-a|\le\delta$, where $a=\Psi'(m)$. Restricting $Z^{\mathrm{ind}}$ to this nearly homogeneous slice yields a standard Derrida REM~\cite{Derrida1981} of i.i.d.\ binomial levels: for every $x\in[0,1)$ with $\gamma I(x)<\Sigma(m)-m\delta$ ($I(x)=\log 2-h((1+x)/2)$), the second-moment method on levels exceeding $Mx-2$ gives $\liminf\phi_L^{\mathrm{ind}}\ge a-\delta+(\Sigma(m)-m\delta)-\gamma I(x)+\beta\gamma x$. Letting $\delta\downarrow 0$ and applying Legendre duality $\sup_{\gamma I(x)<\Sigma}[{\Sigma-\gamma I(x)+\beta\gamma x}]=\inf_{0<t\le 1}[\Sigma+\gamma\log\cosh(t\beta)]/t$ ($D(u)=I(\tanh u)$) yields $\liminf\phi_L^{\mathrm{ind}}\ge a+\inf_{0<t\le 1}[\Sigma(m)+\gamma\log\cosh(t\beta)]/t$. Now let $m_0=m_{\mathrm{opt}}(\beta,\gamma)\in(0,1]$ minimize~\eqref{eq:P_beta}. If $m_0\in(0,1)$, setting $a_0=\Psi'(m_0)$ and $s_0=\Sigma(m_0)$ gives $\gamma D(m_0\beta)=s_0$ by stationarity; hence $t=m_0$ also minimizes $[s_0+\gamma\log\cosh(t\beta)]/t$ over $0<t\le 1$, and adding~$a_0$ recovers $P(\beta,\gamma)$. If $m_0=1$, taking slices with $m\uparrow 1$ sends $(a,\Sigma(m))\to(\Psi'(1^-),\Sigma(1))$ with $\Sigma(1)=\frac12\log 3>0$; continuity of the slice minimum and $\gamma D(\beta)\le\Sigma(1)$ place the minimizer at $t=1$, again recovering $P(\beta,\gamma)$ and the three regimes according to whether $\gamma D(m\beta)=\Sigma(m)$ falls at $m=1$, inside $(m_*,1)$, or on $\Sigma(m)=c$ ($m\le m_*$). (In the subregime $\gamma\log(1+\tanh^2\beta)<\alpha_0$,~\eqref{eq:g2_decay} also gives $\E[(Z^{\mathrm{ind}})^2]/(\E Z^{\mathrm{ind}})^2\to 1$ directly.) Because $\Psi(m)/m\ge c/m\to+\infty$ as $m\downarrow 0$, $m_{\mathrm{opt}}(\beta,\gamma)>0$, where $\log\cosh(m_{\mathrm{opt}}\beta)>0$ for $\beta>0$, ensuring strict monotonicity in~$\gamma$; as $\gamma\to\infty$, $\gamma D(m\beta)=c$ gives $m_{\mathrm{opt}}\beta\sim\sqrt{2c/\gamma}$ and $P(\beta,\gamma)\sim\beta\sqrt{2c\gamma}$.
\end{proof}

The class-size statements in the condensed regimes also hold as Gibbs concentration statements. Indeed, fix $m_0=m_{\mathrm{opt}}\in(0,1)$, $a_0=\Psi'(m_0)$, and $\varepsilon>0$. Bilateral Chernoff bounds under the $g_\mu^{m_0}$-tilted measure, using differentiability of $\Psi$, give some $\kappa>0$ such that
\[
 \sum_{\mu:\,|L^{-1}\log g_\mu-a_0|>\varepsilon}g_\mu^{m_0}
 \le \exp\{L[\Psi(m_0)-\kappa+o(1)]\}.
\]
For the partition sum $Z_{\mathrm{bad}}^{\mathrm{ind}}$ restricted to these classes, the fractional-moment bound gives $\E[(Z_{\mathrm{bad}}^{\mathrm{ind}})^{m_0}]\le\exp\{L[m_0P(\beta,\gamma)-\kappa+o(1)]\}$. Markov's inequality and the slice lower bound used in the proof (which holds in probability) imply $Z_{\mathrm{bad}}^{\mathrm{ind}}/Z^{\mathrm{ind}}\to0$ in probability. For $m_0\le m_*$, $\Psi'(m_0)=0$, giving the stated subexponential class sizes.

The term 1-RSB here refers to the variational pressure and the regimes of its minimizer. Theorem~\ref{thm:REM} does not assert convergence of the Gibbs weights to a Poisson--Dirichlet law or determine their limiting overlaps; the discrete-energy effects are discussed in Appendix~\ref{app:participation}.

\section{Bit-by-Bit Doob Filtration, Twin Martingales, and Orbit Decomposition}\label{sec:martingale}

To isolate the effect of common disorder~$J$ from sampling noise, we reveal the binary bits of $J=\sum_{t=0}^{M-1}j_t 2^t$ one by one from least significant bit ($t=0$) to most significant bit ($t=M-1$). Physically, this bit-by-bit filtration acts as a \emph{causal time evolution}: because each step of~$T$ divides by~$2$, exactly $t$~divisions by~$2$ have taken place between step~$L$ and step~$L+t$, so $j_t\in\{0,1\}$ is the fresh bit of~$J$ entering the parity decision at time~$t$. Specifically, $T^t(3^K J+b)\bmod 2$ depends only on $J_{<t}+j_t 2^t$ ($J_{<t}=\sum_{s<t}j_s 2^s$), and by~\eqref{eq:affine} at depth~$t$, flipping $j_t$ from~$0$ to~$1$ shifts $T^t(3^K J_{<t}+b)$ by a power of~$3$ (always odd)---\emph{acting like a single global coin toss that simultaneously inverts the instantaneous parity spin of every class~$\mu$}. Setting $\epsilon_t=2j_t-1\in\{-1,+1\}$ independent of the past $\mathcal F_t=\sigma(j_0,\ldots,j_{t-1})$ and $\eta_{\mu,t}=-\sigma(T^t(3^K J_{<t}+b))\in\{-1,+1\}$ ($\mathcal F_t$-measurable), the spin factorizes as $\sigma_{\mu,t}(J)=\epsilon_t\eta_{\mu,t}$.

With past Gibbs weights $p_{\mu,t}\propto g_\mu\exp(\beta\sum_{s<t}\epsilon_s\eta_{\mu,s})$, instantaneous magnetization $A_t(\beta)=\sum_\mu p_{\mu,t}\eta_{\mu,t}\in[-1,1]$, and $q=\tanh\beta$, the partition ratio is $Z_{t+1}/Z_t=\cosh\beta\,(1+\epsilon_t A_t q)$. Separating the conditional mean $\frac12\log(1-A_t^2 q^2)$ from the centered increment $\Delta_t=\epsilon_t\operatorname{artanh}(A_t q)$ gives the exact Doob semimartingale decomposition
\begin{equation}\label{eq:doob_decomp}
 \log Z(J) = L\log 2 + M\log\cosh\beta + \sum_{t=0}^{M-1}\Delta_t + \frac12\sum_{t=0}^{M-1}\log\!\big(1 - A_t(\beta)^2\tanh^2\beta\big) .
\end{equation}
Similarly, in the independent control, $Z_{t+1}^{\mathrm{ind}}/Z_t^{\mathrm{ind}}=\cosh\beta\,(1+B_t^{\mathrm{ind}}\tanh\beta)$ where $B_t^{\mathrm{ind}}=\sum_\mu p_{\mu,t}^{\mathrm{ind}}\xi_{\mu,t}$ is conditionally symmetric. Conditional averaging over the fresh arithmetic coin, and over the sign symmetry of $B_t^{\mathrm{ind}}$, yields twin finite-size identities:
\begin{equation}\label{eq:martingales}
 \phi_{a,L}-\phi_L^{\mathrm{arith}} = -\frac{1}{2L}\sum_{t=0}^{M-1}\E\log\!\big(1-A_t^2\tanh^2\beta\big),\;\;
 \phi_{a,L}-\phi_L^{\mathrm{ind}} = -\frac{1}{2L}\sum_{t=0}^{M-1}\E\log\!\big(1-(B_t^{\mathrm{ind}})^2\tanh^2\beta\big).
\end{equation}
Since $z\tanh^2\beta\le -\log(1-z\tanh^2\beta)\le (2\log\cosh\beta)z$ on $[0,1]$, at fixed $\gamma,\beta>0$ the arithmetic pressure gap to the annealed value vanishes if and only if $M^{-1}\sum_{t<M}\E[A_t(\beta)^2]\to 0$, mirroring directed polymer localization~\cite{CometsShigaYoshida2003}. Numerically, estimating $\phi_L^{\mathrm{ind}}-\phi_L^{\mathrm{arith}}$ via the difference of~\eqref{eq:martingales} removes the centered $O(\beta)$ martingale increments from the estimator and reduces empirical Monte Carlo variance at high temperature ($\beta\in[0.15,0.30]$) by factors of $1.7\times 10^3$ to $5.2\times 10^4$. This is an empirical variance comparison. Although each increment is conditionally averaged, later drifts depend on earlier bits; the full drift sum is not generally a conditional expectation of the full raw estimator with respect to one fixed sigma-field. A universal variance reduction is therefore not asserted.

\begin{proposition}[Concentration around predictable drift, variance criterion, and orbit weights]\label{prop:limit_crit}
For all $\gamma>0$ and $\beta>0$:
\begin{enumerate}
\item \emph{(Sub-Gaussian concentration around predictable drift).} Denoting the random predictable drift in~\eqref{eq:doob_decomp} by $D_M(J):=\frac12\sum_{t<M}\log(1-A_t^2\tanh^2\beta)\le 0$, one has for all $L,M\ge 1$ and $u>0$,
\begin{equation}\label{eq:azuma}
 \Prb_J\!\left(\left|\frac{1}{L}\log Z(J) - \phi_{a,L}(\beta,\gamma) - \frac{1}{L}D_M(J)\right| \ge u\right) \le 2\exp\!\left(-\frac{L^2 u^2}{2M\beta^2}\right).
\end{equation}
In particular, since $D_M(J)\le 0$, the upper tail above the annealed pressure satisfies $\Prb_J(L^{-1}\log Z(J)\ge\phi_{a,L}+u)\le\exp(-L^2 u^2/(2M\beta^2))$, whereas self-averaging of $L^{-1}\log Z(J)$ around its mean $\phi_L^{\mathrm{arith}}$ additionally requires controlling fluctuations of~$L^{-1}D_M(J)$.
\item \emph{($L^2$ second-moment criterion).} Whenever $\lim_{L\to\infty}\E_J[Z(J)^2]/(\E_J Z)^2=1$, the quenched pressure converges to the annealed limit, $\lim_{L\to\infty}\phi_L^{\mathrm{arith}}(\beta,\gamma)=\phi_a(\beta,\gamma)=P(\beta,\gamma)$.
\item \emph{(Coalescing-orbit decomposition).} Grouping at step~$t$ all affine classes occupying the same integer $Y=y_\mu(t)=T^t(3^{K_\mu}J+b_\mu)$ into the orbit weight $P_t(Y)=\sum_{\mu:y_\mu(t)=Y}p_{\mu,t}(\beta)$, one has
\begin{equation}\label{eq:orbit_decomp}
 A_t(\beta)^2 = \mathrm{Coal}_t(\beta) + \sum_{Y_1\neq Y_2} P_t(Y_1)P_t(Y_2)\,\sigma(Y_1)\sigma(Y_2),\qquad
 \mathrm{Coal}_t(\beta) := \sum_Y P_t(Y)^2 .
\end{equation}
\end{enumerate}
\end{proposition}

\begin{proof}
(1)~In~\eqref{eq:doob_decomp}, $\Delta_t=\epsilon_t\operatorname{artanh}(A_t(\beta)\tanh\beta)$ satisfies $\E[\Delta_t\mid\mathcal F_t]=0$ and $|\Delta_t|\le\operatorname{artanh}(\tanh\beta)=\beta$; Azuma--Hoeffding's inequality applied to $\sum_{t=0}^{M-1}\Delta_t$ yields~\eqref{eq:azuma}.
(2)~If $\E[Z^2]/(\E Z)^2\to 1$, then $\mathrm{Var}(Z/\E Z)\to 0$, so $Z/\E Z\to 1$ in probability and $L^{-1}\log Z-\phi_{a,L}=L^{-1}\log(Z/\E Z)\to 0$ in probability; since $|L^{-1}\log Z-\log 2|\le\beta M/L$ is uniformly bounded, dominated convergence gives $\phi_L^{\mathrm{arith}}-\phi_{a,L}\to 0$.
Here $\phi_a=P$ follows by squeezing the limiting arithmetic pressure between its annealed limit and the universal upper bound $P\le\phi_a$.
(3)~Since $\epsilon_t^2=1$, $A_t(\beta)^2=(\sum_Y P_t(Y)\sigma(Y))^2$, whose diagonal $Y_1=Y_2$ equals $\mathrm{Coal}_t(\beta)$.
\end{proof}

\begin{remark}[Arithmetic meaning of the subcritical limit]
At $t=0$ and $\beta=0$, $A_0(0)=-2^{-L}\sum_{r=0}^{2^L-1}\sigma(T^L(r))$ is the average bias of the $(L+1)$-st Syracuse parity over $\{0,\ldots,2^L-1\}$---the first step past the dyadic bijection horizon~\cite{BernsteinLagarias1996}. At fixed $\gamma,\beta>0$, equality of the limiting arithmetic and annealed pressures forces the squared predictive bias under the evolving Gibbs weights to vanish in Ces\`aro mean by~\eqref{eq:martingales}. This statement controls neither the first prediction alone nor the bias under uniform weights at $\beta=0$.
\end{remark}

\section{Two Critical Horizons, Orbit Extinction, and \texorpdfstring{$\gamma^0$}{gamma\textasciicircum 0} Saturation}\label{sec:horizons}

\subsection{Bulk Coalescence Scale \texorpdfstring{$\gamma_c = \tau(1/2)$}{gamma\_c = tau(1/2)} and Unconditional High-Temperature Separation}

Consider two initial residues $r_1,r_2\in\{0,\ldots,2^L-1\}$ driven by the same~$J$. Whenever at step $L+t$ ($t=\tau L$) the two trajectories $x_i=2^L J+r_i$ share the same cumulative odd-step count $K_{L+t}(x_1)=K_{L+t}(x_2)=K$, applying~\eqref{eq:b_formula} at depth $L+t$ cancels the leading $3^K J/2^t$ term identically:
\begin{equation}\label{eq:packet_width}
 \big|T^{L+t}(2^L J+r_1) - T^{L+t}(2^L J+r_2)\big|
 \le \frac{3^K|r_1-r_2|}{2^{L+t}} + \left|\sum_{j=1}^K 3^{j-1}\big(2^{-S_j^{(1)}} - 2^{-S_j^{(2)}}\big)\right|.
\end{equation}
Under the unconditioned uniform law each marginal has $K=(L+t)/2+O_{\Prb}(\sqrt{L+t})$. The carry is tight. Indeed its recursion $R'=(3^eR+e)/2$ gives $\E\sqrt{R'}\le (1+\sqrt3)\E\sqrt R/(2\sqrt2)+1/(2\sqrt2)$ with a contraction factor below one. This also gives $O_{\Prb}(1)$ for the difference of the two carries without conditioning on equal counts. The central value of $3^K/2^t$ is $\exp\{L[\frac12\log3-\tau(\log2-\frac12\log3)]\}$ for $t=\tau L$. At the following scale its exponent vanishes and the central width equals one, with fluctuations of order $\sqrt L$ in its logarithm.
\begin{equation}\label{eq:gamma_c}
 \gamma_c := \tau(1/2) = \frac{\frac12\log 3}{\log 2 - \frac12\log 3} = \frac{\log 3}{\log(4/3)} \simeq 3.81884 .
\end{equation}
\begin{proposition}[Distances and collisions for a uniform pair]\label{prop:pair_scale}
Fix $\gamma>0$, $M=\lfloor\gamma L\rfloor$. Draw $r_1,r_2$ independently and uniformly, with a common uniform $J$. Write $X_i(t)=T^{L+t}(2^LJ+r_i)$. At each $0\le t\le M$ let $a_{L,t}$ be the probability that the two affine functions of the unread quotient $\lfloor J/2^t\rfloor$ are identical. For some $c_1>0$, uniformly in those dates,
\begin{equation}\label{eq:uniform_collision}
 0\le \E[\mathrm{Coal}_t(0)]-a_{L,t}\le O(e^{-c_1 L}).
\end{equation}
If $0<\gamma<\gamma_c$, there is $c_2>0$ such that
\[
 \Prb\!\left(\min_{0\le t\le M}|X_1(t)-X_2(t)|\ge e^{c_2L}\right)
 \ge1-O(e^{-c_2L}).
\]
\end{proposition}
\begin{proof}
Put $N=L+t$, $u_i=r_i/2^L$, $K_i=K_N(2^LJ+r_i)$ and $W_i=3^{K_i}2^{-t}$. The expansion above gives
\[
 X_i(t)=W_i(J+u_i)+R_i,\qquad
 X_i(t)=3^{K_i}\lfloor J/2^t\rfloor+B_i,\quad
 B_i=T^N(2^L(J\bmod 2^t)+r_i).
\]
The parities used in these expressions do not depend on the unread quotient. At equal counts the two integers coincide exactly when the two intercepts do. At unequal counts and $J\ge1$ the linear parts differ by at least $\min_i W_i(3J-J-1)\ge J\min_i W_i$. Outside an event of exponentially small probability we have, simultaneously in $t$,
\[
 J\ge2^M e^{-\epsilon L},\qquad K_i\ge N/3,\qquad R_i\le e^{\epsilon L}
\]
for each sufficiently small fixed $\epsilon>0$. Use the uniform grid for $J$, a binomial tail for each count, the square-root moment above for the remainders and a union over dates. Then $J\min_i W_i\ge3^{L/3}e^{-\epsilon L}$, which dominates the remainders. Averaging the integer collision probability of the two uniform labels gives $\E[\mathrm{Coal}_t(0)]$ by~\eqref{eq:orbit_decomp}. This proves~\eqref{eq:uniform_collision}.

Below $\gamma_c$ put $b=(\log3)/2-\gamma(\log2-(\log3)/2)>0$. The same bounds give $W_i\ge e^{3bL/4}$, $R_i\le e^{bL/4}$ and $J\ge1$ simultaneously except with exponentially small probability. Also $|u_1-u_2|\ge e^{-bL/4}$ except with exponentially small probability by independence on the grid. Even at equal counts the linear parts then differ by at least $e^{bL/2}$. Subtract the remainders and decrease $c_2$ to absorb the exceptional probability.
\end{proof}

\para{The uniform pair as a diagnostic}
To relate this calculation to other sampling experiments, take $t=\lfloor\tau L\rfloor$ with $0\le\tau\le\gamma$. The unbiased signed count difference divided by $\sqrt L$ has a nondegenerate Gaussian limit for $\tau\le\gamma_c$~\cite{Gibbs}. In this range $a_{L,t}\to0$ since equal counts are necessary. For $\tau>\gamma_c$ a balanced merger during the unbiased preparation has probability bounded away from zero~\cite{Pair}. Thus
\[
 \E[\mathrm{Coal}_t(0)]\longrightarrow0\quad(\tau\le\gamma_c),\qquad
 \liminf_{L\to\infty}\E[\mathrm{Coal}_t(0)]>0\quad(\tau>\gamma_c).
\]
These comparisons use the uniform pair. The pressure bounds below are independent of them.

\begin{figure}[tbp]
\centering
\includegraphics[width=\linewidth]{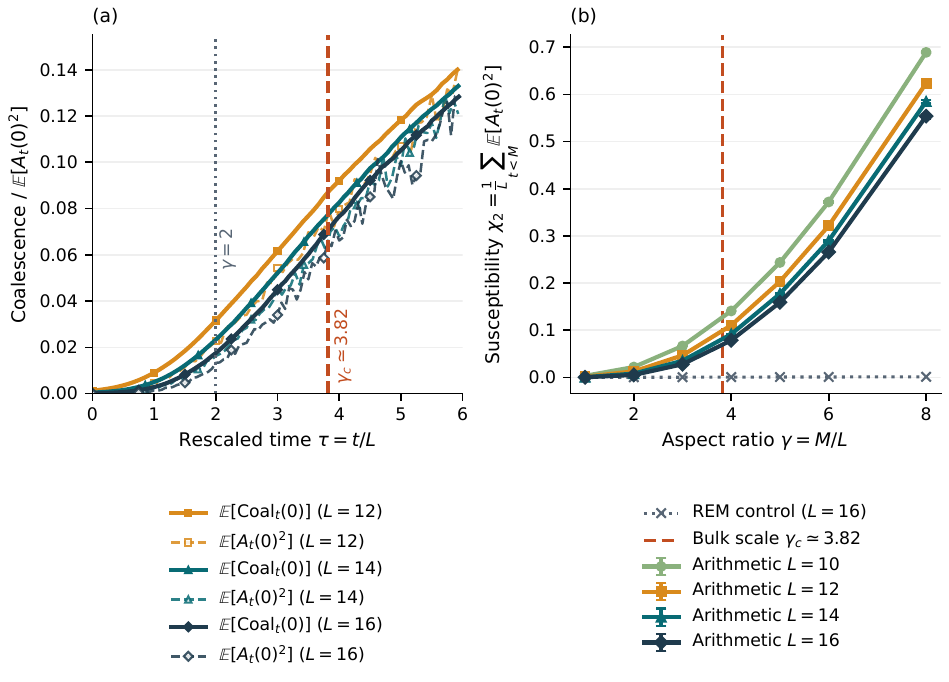}
\caption{(a)~Estimates of $\E[\mathrm{Coal}_t(0)]$ and $\E[A_t(0)^2]$ for the uniform ensemble against $\tau=t/L$. Their numerical proximity is a finite-size observation. (b)~The susceptibility $\chi_2(\gamma,L)$ around $\gamma_c\simeq3.82$. The uniform collision threshold alone does not determine the susceptibility on its right.}
\label{fig:transition}
\end{figure}

The susceptibility at zero inverse temperature is
\[
 \chi_2(\gamma,L)=\lim_{\beta\to0}\frac{2(\phi_{a,L}-\phi_L^{\rm arith})}{\beta^2}
 =L^{-1}\sum_{t<M}\E[A_t(0)^2].
\]
The sum also equals $(M-2\E D_M^{\rm pair})/L$ for the number $D_M^{\rm pair}$ of disagreements of the uniform pair. The short-window partition argument in~\cite{Gibbs} gives $D_M^{\rm pair}/L\to\gamma/2$ in probability for $\gamma\le\gamma_c$, so boundedness gives $\chi_2\to0$ there. Above $\gamma_c$ the observed increase in Figure~\ref{fig:transition}b still calls for a proof. The off-diagonal term in~\eqref{eq:orbit_decomp} has a sign that can vary. For comparison, $\chi_2^{\rm ind}=(M/L)\sum_\mu(g_\mu/2^L)^2=O(L e^{-\alpha_0 L})$. Passing from a derivative at $\beta=0$ to a fixed $\beta>0$ would require uniform control near $\beta=0$.

Remarkably, however, one can bypass pairwise correlations altogether at high temperature by tilting the full microstate bundle under the annealed Boltzmann measure and compressing typical trajectories collectively. Under the annealed tilted law on $(r,J)$, the first $L$ parity bits remain fair while the post-horizon bits become i.i.d.\ $\mathrm{Bernoulli}(p_\beta)$ with $p_\beta=\frac12(1+\tanh\beta)$, drifting down at rate $\lambda_\beta:=\log 2-p_\beta\log 3>0$ whenever $0<\beta<\beta_{\max}:=\operatorname{artanh}(\frac{2\log 2}{\log 3}-1)\simeq 0.2681$. Define the high-temperature compression horizon
\begin{equation}\label{eq:gamma_HT}
 \gamma_{\mathrm{HT}}(\beta) := \frac{\log 3}{2\lambda_\beta} = \frac{\frac12\log 3}{\log 2 - \frac{1+\tanh\beta}{2}\log 3} \qquad (0<\beta<\beta_{\max}),
\end{equation}
which converges down to $\lim_{\beta\downarrow 0}\gamma_{\mathrm{HT}}(\beta)=\gamma_c\simeq 3.81884$.

\begin{theorem}[Unconditional high-temperature separation down to $\gamma_c$]\label{thm:HT_sep}
For every $0<\beta<\beta_{\max}$ ($\lambda_\beta>0$) and every $\gamma>\gamma_{\mathrm{HT}}(\beta)$, one has
\begin{equation}\label{eq:HT_strict}
 \limsup_{L\to\infty}\phi_L^{\mathrm{arith}}(\beta,\gamma) < \phi_a(\beta,\gamma) .
\end{equation}
Consequently, Theorem~\ref{thm:REM}(2) yields the strict gap
\[
 \limsup_{L\to\infty}\phi_L^{\mathrm{arith}}(\beta,\gamma)
 <P(\beta,\gamma)=\lim_{L\to\infty}\phi_L^{\mathrm{ind}}(\beta,\gamma)
\]
throughout the paramagnetic REM window $\gamma_{\mathrm{HT}}(\beta)<\gamma\le\frac{\log 3}{2D(\beta)}$ (e.g.\ $8.852<\gamma\le 49.38$ at $\beta=0.15$, covering $\gamma=10$ and $\gamma=12$ in Table~\ref{tab:pressions}), and hence for \emph{every} $\gamma>\gamma_c$ at all sufficiently small $\beta>0$.
\end{theorem}

\begin{proof}
Choose $\gamma_1\in(\gamma_{\mathrm{HT}}(\beta),\gamma)$, set $M_1=\lfloor\gamma_1 L\rfloor$, $M_2=M-M_1$, and split $J=2^{M_1}J_2+J_1$. Write $Z(J)=\sum_{r=0}^{2^L-1}e^{\beta S_r(J)}$ with $\E_J[Z]=2^L(\cosh\beta)^M=e^{L\phi_{a,L}}$. Under the annealed tilted probability $\mathbb Q(r,J)=2^{-(L+M)}(\cosh\beta)^{-M}e^{\beta S_r(J)}$, dyadic bijection makes the $L$~initial parity bits of~$r$ i.i.d.\ $\mathrm{Bernoulli}(1/2)$ and the $M$~subsequent parity bits $(\xi_0,\ldots,\xi_{M-1})$ independently i.i.d.\ $\mathrm{Bernoulli}(p_\beta)$. Fix $\varepsilon>0$ small enough that $\frac12\log 3-\gamma_1\lambda_\beta+(2\log 3)\varepsilon<0$ and $\beta\sqrt{2\varepsilon(\gamma-\gamma_1)}\le\frac13(\gamma-\gamma_1)\log\cosh\beta$. Call a microstate $r$ \emph{good} at~$J_1$ ($r\in\mathcal R_{\mathrm{good}}(J_1)$, an event independent of~$J_2$) if: (i)~$|K_0(r)-L/2|\le\varepsilon L$; (ii)~$|K_1(r,J_1)-p_\beta M_1|\le\varepsilon L$; and (iii)~every length-$s$ suffix ($1\le s\le M_1$) of the $M_1$-block satisfies $K_{\mathrm{suf}}(s)\log 3-s\log 2\le\varepsilon L$. Under~$\mathbb Q$, Hoeffding's inequality bounds violations~(i) and~(ii) by $2e^{-2\varepsilon^2 L}+2e^{-2\varepsilon^2 L^2/M_1}$; for~(iii), each backward step increment $\xi_{M_1-t}\log 3-\log 2$ has negative $\mathbb Q$-mean $-\lambda_\beta<0$, hence moment generating function $<1$ at some $\theta>0$, so a union bound over $1\le s\le M_1$ bounds violation~(iii) by $M_1 e^{-\theta\varepsilon L}$. Thus $\E_J[Z_{\mathrm{bad}}]=\E_J[Z]\,\mathbb Q(r\notin\mathcal R_{\mathrm{good}}(J_1))\le\exp(L(\phi_a-a_\varepsilon)+o(L))$ for some $a_\varepsilon>0$.

For fixed~$J_1$ and any $r\in\mathcal R_{\mathrm{good}}(J_1)$ with weights $(k_0,k_1)$,~\eqref{eq:affine} and~\eqref{eq:b_formula} give $T^{L+M_1}(2^L J+r)=3^{k_0+k_1}J_2+B(J_1,r)$ where $B(J_1,r)=3^{k_0+k_1}J_1/2^{M_1}+3^{k_1}b_r/2^{M_1}+\sum_{j=1}^{k_1}3^{j-1}2^{-S_j}$. Here $0\le b_r<3^{k_0}$ gives $3^{k_1}b_r/2^{M_1}<\exp(L[\frac12\log 3-\gamma_1\lambda_\beta+(2\log 3)\varepsilon]+O(1))\le 1$ for large~$L$, while at the $j$-th odd step from the end of the $M_1$-block ($s=S_j$) one has $K_{\mathrm{suf}}(S_j)=j$, so~(iii) yields $3^{j-1}2^{-S_j}\le\frac13 e^{\varepsilon L}$ and $\sum_{j=1}^{k_1}3^{j-1}2^{-S_j}\le M_1 e^{\varepsilon L}$. Across all $(L+1)(M_1+1)$ weight pairs $(k_0,k_1)$, good microstates therefore occupy \emph{deterministically} at most $N_L=(L+1)(M_1+1)(3+M_1 e^{\varepsilon L})=e^{\varepsilon L+o(L)}$ depth-$(L+M_1)$ affine classes $\nu=(k_0+k_1,B)$, whence $Z_{\mathrm{good}}(J)\le Z_{M_1}(J_1)\max_{1\le\nu\le N_L}e^{\beta S_\nu^{(2)}(J_2)}$. Setting $\eta=\frac13(\gamma-\gamma_1)\log\cosh\beta>0$, Markov's inequality $\Prb_{J_1}(Z_{M_1}\ge e^{\eta L/2}\E Z_{M_1})\le e^{-\eta L/2}$ and a sub-Gaussian union bound over $N_L$~sums of $M_2$~fair Rademacher variables in~$J_2$ yield, with probability $1-o(1)$,
\[
 \frac{1}{L}\log Z_{\mathrm{good}}(J) \le \log 2 + \gamma_1\log\cosh\beta + \beta\sqrt{2\varepsilon(\gamma-\gamma_1)} + \eta \le \phi_a(\beta,\gamma) - \frac13(\gamma-\gamma_1)\log\cosh\beta .
\]
Since Markov's inequality also gives $\Prb_J(L^{-1}\log Z_{\mathrm{bad}}\ge\phi_a-a_\varepsilon/2)\le e^{-a_\varepsilon L/2+o(L)}\to 0$, we obtain $L^{-1}\log Z(J)\le\phi_a-\delta_*$ with probability $1-o(1)$ for $\delta_*=\frac12\min\{\frac13(\gamma-\gamma_1)\log\cosh\beta,a_\varepsilon/2\}>0$, and the deterministic bound $L^{-1}\log Z(J)\le\log 2+\beta\gamma$ transfers this strict gap to $\phi_L^{\mathrm{arith}}=\E_J[L^{-1}\log Z(J)]$. Finally, for $\gamma\le\frac{\log 3}{2D(\beta)}$, $\beta\le\beta_1(\gamma)$ gives $\phi_a(\beta,\gamma)=P(\beta,\gamma)=\lim_L\phi_L^{\mathrm{ind}}(\beta,\gamma)$, while $\gamma_{\mathrm{HT}}(\beta)\downarrow\gamma_c$ and $\frac{\log 3}{2D(\beta)}\sim\frac{\log 3}{\beta^2}\to+\infty$ as $\beta\downarrow 0$.
\end{proof}

\subsection{Condensed-Phase Separation and Algebraic Closure of Thresholds}

In the condensed phase ($\beta>\beta_1(\gamma)$), Boltzmann weights select tilted branches of odd-step frequency $p(u)=(1+\tanh u)/2>1/2$ ($u=m\beta$), contracting at rate $\lambda(u):=\log 2-p(u)\log 3$ while rarefying energetically at rate $D(u)=\log 2-h(p(u))$. Solving $\lambda(u)=D(u)$ cancels $\log 2$ identically into $h(p(u))=p(u)\log 3$, i.e., \emph{precisely $p(u)=p_*$}. Hence the threshold $u_{\mathrm{th}}$ and associated horizons admit closed forms in terms of~$p_*$ and~$c$:
\begin{equation}\label{eq:gamma_th}
\begin{aligned}
 u_{\mathrm{th}} &= \frac12\log\frac{p_*}{1-p_*}\simeq 0.221744,&
 D(u_{\mathrm{th}}) &= \log 2 - c \simeq 0.023994,\\
 \gamma_{\mathrm{th}}^{(1)} &:= \frac{\frac12\log 3}{\log 2-c}\simeq 22.8938,&
 \tau_{\mathrm{ext}} &:= \frac{c}{\log 2-c}\simeq 27.8887,
\end{aligned}
\end{equation}
revealing both the exact coincidence $\tau_{\mathrm{ext}}=\tau(p_*)$ with~\eqref{eq:tau_p} at $p=p_*$ and the triple meeting point $\gamma_{\mathrm{HT}}(u_{\mathrm{th}})=\frac{\log 3}{2D(u_{\mathrm{th}})}=\gamma_{\mathrm{th}}^{(1)}$ joining Theorem~\ref{thm:HT_sep} seamlessly to the condensed-phase regime below.

\begin{theorem}[Strict condensed-phase depression and full-ray gluing]\label{thm:sep}\leavevmode
Whenever $\beta>0$ and $\gamma>0$ are such that the minimizer $m_{\mathrm{opt}}=m_{\mathrm{opt}}(\beta,\gamma)$ of~\eqref{eq:P_beta} satisfies $m_{\mathrm{opt}}<1$ and $m_{\mathrm{opt}}\beta<u_{\mathrm{th}}$, one has $\limsup_{L\to\infty}\phi_L^{\mathrm{arith}}(\beta,\gamma)<P(\beta,\gamma)=\lim_{L\to\infty}\phi_L^{\mathrm{ind}}(\beta,\gamma)$. In particular:
\begin{enumerate}
\item For every $\gamma>\gamma_{\mathrm{th}}^{(1)}$, there exists a nonempty open interval of inverse temperatures above $\beta_1(\gamma)$ on which $\limsup_{L\to\infty}\phi_L^{\mathrm{arith}}(\beta,\gamma) < P(\beta,\gamma)$; combined with Theorem~\ref{thm:HT_sep}, for every $0<\beta<u_{\mathrm{th}}\simeq 0.22174$, strict separation holds across the entire unbroken ray $\gamma>\gamma_{\mathrm{HT}}(\beta)$.
\item For every $\gamma>\tau_{\mathrm{ext}}$, the strict inequality $\limsup_{L\to\infty}\phi_L^{\mathrm{arith}}(\beta,\gamma) < P(\beta,\gamma)$ holds throughout the condensed phase $\beta>\beta_1(\gamma)$.
\end{enumerate}
\end{theorem}

\begin{proof}
Suppose $m=m_{\mathrm{opt}}(\beta,\gamma)\in(0,1)$ obeys $u:=m\beta<u_{\mathrm{th}}$, ensuring $\lambda(u)>D(u)>0$. Since $\gamma D(u)=\Sigma(m)\in[\frac12\log 3,c]$, this condition holds in particular just above $\beta_1(\gamma)$ whenever $\gamma>\gamma_{\mathrm{th}}^{(1)}$, and for all $\beta>\beta_1(\gamma)$ whenever $\gamma>\tau_{\mathrm{ext}}$.

\emph{Block decomposition and class counts.}
Fix $\gamma_1\in(0,\gamma)$, set $M_1=\lfloor\gamma_1 L\rfloor$ and $M_2=M-M_1$, and split $J=2^{M_1}J_2+J_1$ into independent uniform blocks. At fixed $J_1$, classify each $\mu=(k_0,b_0)$ by $\alpha=(k_0,k_1,s,u_{\mathrm{suf}})$, where $k_1$ counts odd steps over the first $M_1$ observation steps and $s\in\{0,\ldots,M_1\}$ is the first index attaining
\[
 \tilde h=\max_{0\le s'\le M_1}\lceil K_{1,\mathrm{suf}}(s')\log 3-s'\log 2\rceil\ge0,
 \qquad u_{\mathrm{suf}}=K_{1,\mathrm{suf}}(s).
\]
By~\eqref{eq:affine} and~\eqref{eq:b_formula}, the state at step $L+M_1$ equals $3^{k_0+k_1}J_2+B(J_1,\mu)$. For a fixed tuple~$\alpha$, the possible integers~$B$ lie in an interval containing at most
\[
 N_{\mathrm{arch}}(\alpha)=2+\left\lfloor\frac{3^{k_0+k_1}}{2^{M_1}}+M_1e^{\tilde h}\right\rfloor
\]
integers. Its location may depend on $J_1$, but this cardinality bound is deterministic. Let $C_\alpha(J_1)$ count the initial affine classes in~$\alpha$ and let $W_\alpha(J_1)=\sum_{\mu\in\alpha}g_\mu$. Put
\[
 \rho_\alpha=2^{-M_1}\binom{M_1-s}{k_1-u_{\mathrm{suf}}}\binom{s}{u_{\mathrm{suf}}},
 \qquad \overline C_\alpha=N_{k_0}\rho_\alpha,
 \qquad \overline W_\alpha=\binom{L}{k_0}\rho_\alpha.
\]
Dyadic uniformity gives $\E_{J_1}C_\alpha\le\overline C_\alpha$ and $\E_{J_1}W_\alpha\le\overline W_\alpha$: requiring~$s$ to be the first maximizing suffix can only reduce the number of admissible parity words.

\emph{Pruning and the fractional-moment estimate.}
For $\varepsilon>0$, define
\[
 \mathcal E_\varepsilon=
 \{C_\alpha(J_1)=0\text{ for every }\alpha\text{ with }\overline C_\alpha\le e^{-\varepsilon L}\}.
\]
Markov's inequality and a union bound over $O(L^4)$ tuples give $\Prb(\mathcal E_\varepsilon^c)=O(L^4e^{-\varepsilon L})$. Write $Z_\alpha$ for the contribution to $Z$ from tuple~$\alpha$, and group its initial multiplicities according to the final intercept~$B$. If their grouped weights are $G_{\alpha,B}$, then $\sum_B G_{\alpha,B}=W_\alpha$ and there are at most $\min(C_\alpha,N_{\mathrm{arch}})$ nonempty groups. All members of~$\alpha$ have the same first-block score $2k_1-M_1$, while each group's future score is marginally a sum of $M_2$ fair signs in~$J_2$. Therefore
\[
 \E_{J_2}[Z_\alpha^m\mid J_1]
 \le e^{m\beta(2k_1-M_1)}(\cosh u)^{M_2}
       \min(C_\alpha,N_{\mathrm{arch}})^{1-m}W_\alpha^m.
\]
H\"older's inequality, followed by concavity of $x\mapsto\min(x,N_{\mathrm{arch}})$, yields the explicit count estimate
\[
\begin{aligned}
 \E_{J_1}\!\left[\min(C_\alpha,N_{\mathrm{arch}})^{1-m}W_\alpha^m\right]
 &\le \big(\E_{J_1}\min(C_\alpha,N_{\mathrm{arch}})\big)^{1-m}
       (\E_{J_1}W_\alpha)^m\\
 &\le \min(\overline C_\alpha,N_{\mathrm{arch}})^{1-m}
       \overline W_\alpha^m.
\end{aligned}
\]
Using $(\sum_\alpha Z_\alpha)^m\le\sum_\alpha Z_\alpha^m$, on $\mathcal E_\varepsilon$ only tuples with $\overline C_\alpha>e^{-\varepsilon L}$ contribute. Consequently,
\[
 \E[\mathbf1_{\mathcal E_\varepsilon}Z^m]
 \le (\cosh u)^{M_2}
 \sum_{\alpha:\,\overline C_\alpha>e^{-\varepsilon L}}
 e^{m\beta(2k_1-M_1)}
 \min(\overline C_\alpha,N_{\mathrm{arch}})^{1-m}\overline W_\alpha^m.
\]
The deterministic bound $|\log Z|\le L\log2+\beta M$ makes the exceptional event negligible in $L^{-1}\E\log Z$. Jensen's inequality conditional on $\mathcal E_\varepsilon$, whose probability tends to~$1$, then gives
\[
 \frac1L\E\log Z
 \le \frac{1}{mL}\log\E[\mathbf1_{\mathcal E_\varepsilon}Z^m]+o(1).
\]

\emph{Exponential rates and strict improvement.}
Set $\sigma=s/L\in[0,\gamma_1]$, $p_0=k_0/L$, and
\[
 \gamma_1p_1=\sigma q_s+(\gamma_1-\sigma)q_p,
 \qquad \eta=\max\{0,\sigma(q_s\log3-\log2)\}.
\]
Here $q_s$ and $q_p$ are the odd-step fractions in the suffix and its complement; the fraction for a block of zero length is immaterial. Binomial entropy bounds and Lemma~\ref{lem:Nk} give the rates
\[
\begin{aligned}
 \mathrm{rate}_C&=s(p_0)-\gamma_1\log2
                   +(\gamma_1-\sigma)h(q_p)+\sigma h(q_s),\\
 \mathrm{rate}_W&=\mathrm{rate}_C+h(p_0)-s(p_0),\\
 a_{\mathrm{arch}}&=\max\{0,(p_0+\gamma_1p_1)\log3-\gamma_1\log2,\eta\}.
\end{aligned}
\]
In particular, $L^{-1}\log\overline C_\alpha\le\mathrm{rate}_C+o(1)$ uniformly in the tuples, so the surviving tuples satisfy $\mathrm{rate}_C\ge-\varepsilon-o(1)$. The number of tuples is polynomial in~$L$. Taking $L\to\infty$ and then $\varepsilon\downarrow0$, compactness and continuity give
\[
 m\limsup_{L\to\infty}\phi_L^{\mathrm{arith}}
 \le m\Phi_{\mathrm{UB}}
 :=(\gamma-\gamma_1)\log\cosh u+\max_{\mathrm{rate}_C\ge0}V,
\]
where
\[
 V=(1-m)\min\{\mathrm{rate}_C,a_{\mathrm{arch}}\}
       +m\,\mathrm{rate}_W+m\beta(2\gamma_1p_1-\gamma_1).
\]
Replacing the minimum by $\mathrm{rate}_C$ produces an upper envelope $U\ge V$. Its global maximum is
\[
 \max U=\Psi(m)+\gamma_1\log\cosh u
       =mP(\beta,\gamma)-(\gamma-\gamma_1)\log\cosh u.
\]
It is attained on the compact locus $\mathcal M^*$ characterized by $p_0\log3=s(p_0)=\Sigma(m)$ and odd-step fraction $p(u)$ in each block of positive length. At every such maximizer, $\eta=0$ and
\[
 \mathrm{rate}_C=\Sigma(m)-\gamma_1D(u)=(\gamma-\gamma_1)D(u)>0,
 \qquad
 a_{\mathrm{arch}}=\max\{0,\Sigma(m)-\gamma_1\lambda(u)\}
                 <\mathrm{rate}_C.
\]
Thus $V<U$ throughout~$\mathcal M^*$, including the zero-length-block endpoints. Compactness yields $\max V<\max U$, proving the strict pressure gap.
\end{proof}

\subsection{Extremal Extinction Cone up to \texorpdfstring{$\tau_{\mathrm{ext}}$}{tau\_ext}, Exact Saturation, and the Three Horizon Classes}

\begin{figure}[tbp]
\centering
\includegraphics[width=\linewidth]{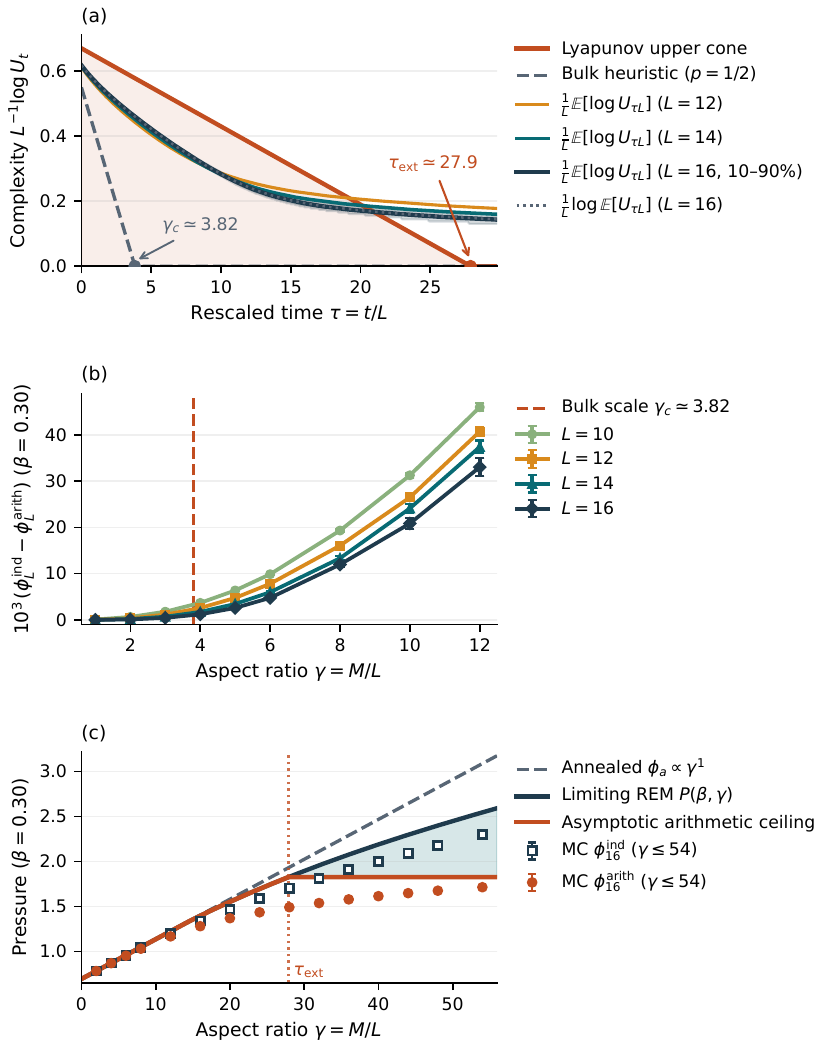}
\caption{(a)~Orbit complexity across $\tau\in[0,30]$ compared with the asymptotic Lyapunov cone~\eqref{eq:extinction_cone}: quenched mean $\frac{1}{L}\E[\log U_{\lfloor\tau L\rfloor}]$ for $L=12,14,16$ (with 10--90\% interdecile band and $\frac{1}{L}\log\E[U_{\lfloor\tau L\rfloor}]$ at $L=16$), showing a finite-size tail near~$\tau_{\mathrm{ext}}$. The small surviving counts are consistent with a diffusive $\sqrt L$ heuristic; neither that polynomial rate nor a corresponding rate for $\E U$ is established by~\eqref{eq:extinction_cone}. (b)~Variance-reduced Monte Carlo gap $10^3(\phi_L^{\mathrm{ind}}-\phi_L^{\mathrm{arith}})$ ($\beta=0.30$) across $\gamma\in[1,12]$. (c)~Pressure comparison at $\beta=0.30$ up to $\gamma=54$: linear annealed growth, $\sqrt\gamma$ asymptotic REM growth, and finite-$L$ arithmetic data. The horizontal line $P(\beta,\tau_{\mathrm{ext}})$ bounds the arithmetic limit superior by~\eqref{eq:saturation}; it is not a proved finite-$L$ ceiling}
\label{fig:horizon_classes}
\end{figure}

Theorems~\ref{thm:HT_sep} and~\ref{thm:sep} established separation for all $\gamma>\gamma_{\mathrm{HT}}(\beta)$ at $0<\beta<u_{\mathrm{th}}$ and, in the condensed phase, under both restrictions $m_{\mathrm{opt}}<1$ and $m_{\mathrm{opt}}\beta<u_{\mathrm{th}}$. By iterating dyadic block decomposition across $K$~stages coupled through the convex Lyapunov combination dictated by~$m_*$, we now prove a linear upper cone for normalized logarithmic complexity (Figure~\ref{fig:horizon_classes}), using the number of distinct surviving orbits $U_t(J)=\#\{T^{L+t}(2^L J+r) : 0\le r<2^L\}$ and, more strongly, the count $\widetilde U_t(J)=\#\{(K_{L+t}(2^L J+r),T^{L+t}(2^L J+r)) : 0\le r<2^L\}$ of distinct depth-$(L+t)$ affine classes. This upper cone reaches zero at $t=\lfloor\tau_{\mathrm{ext}}L\rfloor$. Beyond~$\tau_{\mathrm{ext}}$, this forces the finite-size arithmetic pressure differences $\phi_L^{\mathrm{arith}}(\beta,\gamma)-\phi_L^{\mathrm{arith}}(\beta,\tau_{\mathrm{ext}})$ to tend to zero as $L\to\infty$, separating $\phi^{\mathrm{arith}}$ from $\phi^{\mathrm{ind}}$ \emph{at every fixed $\beta>0$ immediately for all $\gamma>\tau_{\mathrm{ext}}$, without assuming existence of a thermodynamic limit at~$\tau_{\mathrm{ext}}$}.

\begin{theorem}[Orbit extinction cone, exact $\gamma^0$ saturation, and unconditional separation]\label{thm:extinction}\leavevmode
\begin{enumerate}
\item \emph{(Lyapunov extinction cone of orbit complexity).} Fix $\tau\ge0$ and draw $J$ uniformly from $\{0,\ldots,2^{M_L}-1\}$ with $M_L\ge\lfloor\tau L\rfloor$. For every $\delta>0$,
\begin{equation}\label{eq:extinction_cone}
 \Prb_J\!\left(\frac{1}{L}\log U_{\lfloor\tau L\rfloor}(J) \le \frac{1}{L}\log\widetilde U_{\lfloor\tau L\rfloor}(J) \le \max\!\big\{0,\; c - \tau(\log 2 - c)\big\} + \delta\right) \xrightarrow{L\to\infty} 1.
\end{equation}
Under this sampling convention, for every $\tau\ge\tau_{\mathrm{ext}}=\frac{c}{\log 2-c}\simeq 27.8887$, $\frac{1}{L}\log\widetilde U_{\lfloor\tau L\rfloor}(J)\to 0$ in probability.
\item \emph{(Fixed-horizon difference saturation of common-disorder pressure).} For all $\beta\ge 0$ and $\gamma\ge\tau_{\mathrm{ext}}$,
\begin{equation}\label{eq:saturation}
 \lim_{L\to\infty}\Big[\phi_L^{\mathrm{arith}}(\beta,\gamma) - \phi_L^{\mathrm{arith}}(\beta,\tau_{\mathrm{ext}})\Big] = 0,\qquad
 \limsup_{L\to\infty}\phi_L^{\mathrm{arith}}(\beta,\gamma) \le P(\beta,\tau_{\mathrm{ext}}) < +\infty .
\end{equation}
\item \emph{(Separation for all $\gamma>\tau_{\mathrm{ext}}$ at every temperature $\beta>0$).} For every $\beta>0$ and every $\gamma>\tau_{\mathrm{ext}}$,
\begin{equation}\label{eq:uncond_sep_all_beta}
 \limsup_{L\to\infty}\phi_L^{\mathrm{arith}}(\beta,\gamma) \le P(\beta,\tau_{\mathrm{ext}}) < P(\beta,\gamma) = \lim_{L\to\infty}\phi_L^{\mathrm{ind}}(\beta,\gamma),
\end{equation}
The large-horizon comparison is made after $L\to\infty$ at each fixed~$\gamma$: $\phi_a(\beta,\gamma)=\Theta(\gamma)$, $P(\beta,\gamma)=\Theta(\sqrt\gamma)$, and the arithmetic limit superior is bounded uniformly over fixed $\gamma\ge\tau_{\mathrm{ext}}$. Here the notation $\gamma^0$ refers to the difference saturation in~\eqref{eq:saturation}; existence of an arithmetic thermodynamic limit and uniform convergence over growing horizons are not asserted.
\end{enumerate}
\end{theorem}

\begin{proof}
(1)~The case $\tau=0$ follows from $\widetilde U_0=N_{\mathrm{tot}}(L)\le e^{(c+o(1))L}$. For $t=\lfloor\tau L\rfloor$, write $J=J^{(t)}+2^t Q$, where $J^{(t)}$ contains the first $t$ random bits. If $K=K_{L+t}(2^LJ^{(t)}+r)$ and $B=T^{L+t}(2^LJ^{(t)}+r)$, affine composition gives
\[
 T^{L+t}(2^LJ+r)=3^KQ+B.
\]
For every fixed~$Q$, the map $(K,B)\mapsto(K,3^KQ+B)$ is injective. Hence $\widetilde U_t(J)=\widetilde U_t(J^{(t)})$, while $U_t(J)\le\widetilde U_t(J)$ for the full disorder. It suffices to prove the affine-count bound for the uniform prefix $J^{(t)}$, denoted simply~$J$ below. In the original $M=\lfloor\gamma L\rfloor$ model this argument applies for $\tau\le\gamma$.

Fix $\tau>0$, $\delta>0$, an integer $K\ge 1$ with $\Delta\tau:=\tau/K < \delta/(2\log(3/2))$, and $\varepsilon:=\delta/(6K)$. Partition $T_K=\lfloor\tau L\rfloor$ into $K$~blocks $M_j=\lfloor j\tau L/K\rfloor-\lfloor(j-1)\tau L/K\rfloor=\Delta\tau L+O(1)$ ($T_j=M_1+\cdots+M_j$) and write $J=\sum_{j=1}^K 2^{T_{j-1}}J_j$ with independent uniform $J_j\in\{0,\ldots,2^{M_j}-1\}$. For each weight history $\boldsymbol k_j=(k_0,k_1,\ldots,k_j)\in\{0,\ldots,L\}\times\prod_{i=1}^j\{0,\ldots,M_i\}$, let $\mathcal S(\boldsymbol k_j)$ denote the set of distinct integers $B_j(r)=T^{L+T_j}(2^L J_{\le j}+r)$ reached by residues~$r$ making $k_0$~odd steps before~$L$ and $k_i$~odd steps in each block~$i\le j$, with $N(\boldsymbol k_j)=|\mathcal S(\boldsymbol k_j)|$. Since distinct histories $\boldsymbol k_K$ sharing the same total sum $K_{\mathrm{tot}}=k_0+\cdots+k_K$ may land on the same final pair $(K_{\mathrm{tot}},B_K)$, a union bound gives $\widetilde U_{T_K}(J)\le\sum_{\boldsymbol k_K}N(\boldsymbol k_K)$.

\emph{Deterministic Archimedean contraction.} By induction on~$j$, $\mathcal S(\boldsymbol k_j)$ lies inside an interval $[A(\boldsymbol k_j),A(\boldsymbol k_j)+W(\boldsymbol k_j)]$ of deterministic width $W(\boldsymbol k_0)=3^{k_0}$ and $W(\boldsymbol k_j)=(3^{k_j}/2^{M_j})W(\boldsymbol k_{j-1})+(3/2)^{M_j}$: indeed, if $x=3^{k_0+\cdots+k_{j-1}}J_j+B_{j-1}$ ($B_{j-1}\in\mathcal S(\boldsymbol k_{j-1})$) makes $k_j$~odd steps at backward positions $1\le S_1<\cdots<S_{k_j}\le M_j$, then $S_l\ge l$, so~\eqref{eq:b_formula} at depth~$M_j$ gives $T^{M_j}(x)=A(\boldsymbol k_j)+3^{k_j}(B_{j-1}-A(\boldsymbol k_{j-1}))/2^{M_j}+\sum_{l=1}^{k_j}3^{l-1}2^{-S_l}$ with $A(\boldsymbol k_j)=3^{k_j}(3^{k_0+\cdots+k_{j-1}}J_j+A(\boldsymbol k_{j-1}))/2^{M_j}$ independent of~$B_{j-1}$ and $\sum_{l=1}^{k_j}3^{l-1}2^{-S_l}\le\sum_{l=1}^{k_j}3^{l-1}2^{-l}=(3/2)^{k_j}-1<(3/2)^{M_j}$. Setting $p_0=k_0/L$, $p_j=k_j/M_j$, $w_0=p_0\log 3$, and $w_j=\max\{\Delta\tau\log(3/2),\,w_{j-1}-\Delta\tau(\log 2-p_j\log 3)\}$, we have $N(\boldsymbol k_j)\le 1+\lfloor W(\boldsymbol k_j)\rfloor\le D_j e^{Lw_j}$.

The coefficient $m_*$ is unique for the sharp uniform bound by $c$. Indeed $m h(p)+(1-m)p\log3$ equals $c$ at $p_*$ for every $m$. A uniform upper bound by $c$ requires tangency there, hence $m h'(p_*)+(1-m)\log3=0$. Strict concavity for this choice gives sufficiency.

\emph{Conditional Markov pruning and Lyapunov potential.} Set $m_0=s(p_0)\le w_0$, and for $1\le j\le K$, $c_j=m_{j-1}-\Delta\tau(\log 2-h(p_j))+2\varepsilon$ and $m_j=\min(c_j,w_j)$. Given $J_{\le j-1}$, each $B_{j-1}\in\mathcal S(\boldsymbol k_{j-1})$ makes $(3^{k_0+\cdots+k_{j-1}}J_j+B_{j-1})\bmod 2^{M_j}$ uniform, realizing weight~$k_j$ with probability $2^{-M_j}\binom{M_j}{k_j}\le e^{-M_j(\log 2-h(p_j))}$, so $\E_{J_j}[N(\boldsymbol k_j)\mid J_{\le j-1}]\le N(\boldsymbol k_{j-1})e^{-M_j(\log 2-h(p_j))}$. By induction and conditional Markov's inequality, if $N(\boldsymbol k_{j-1})\le C_{j-1}e^{Lm_{j-1}}$, then either $c_j<\varepsilon$, giving $\Prb(N(\boldsymbol k_j)\ge 1\mid J_{\le j-1})\le C'_{j-1}e^{-\varepsilon L}$ (exact branch extinction), or $c_j\ge\varepsilon$, giving $N(\boldsymbol k_j)\le\min(C'_{j-1}e^{Lc_j},D_j e^{Lw_j})\le C_j e^{Lm_j}$ outside probability $e^{-2\varepsilon L}$. By a union bound over all $\sum_{j=1}^K O(L^{j+1})=O(L^{K+1})$ tuples ($K$~fixed), with probability $1-O(L^{K+1}e^{-\varepsilon L})\to 1$, every surviving tuple ($N(\boldsymbol k_K)\ge 1$) obeys $N(\boldsymbol k_K)\le C_K e^{Lm_K(\boldsymbol k_K)}$. Now $m_j\le c_j\le m_{j-1}+2\varepsilon$ since $h(p_j)\le\log 2$. If $w_{j_0}=\Delta\tau\log(3/2)$ for some $j_0\ge 1$, then $m_K\le m_{j_0}+2K\varepsilon\le\Delta\tau\log(3/2)+2K\varepsilon < \frac56\delta$. Otherwise $w_j=w_{j-1}-\Delta\tau(\log 2-p_j\log 3)$ for all $1\le j\le K$, and the convex Lyapunov potential $\Lambda_j:=m_* m_j+(1-m_*)w_j$ satisfies $\Lambda_0\le m_* h(p_0)+(1-m_*)p_0\log 3\le c$ by~\eqref{eq:lyap_id} and
\[
\begin{aligned}
 \Lambda_j \le m_* c_j + (1-m_*)w_j
 &= \Lambda_{j-1} - \Delta\tau\Big[\log 2 - \big(m_* h(p_j)+(1-m_*)p_j\log 3\big)\Big] + 2m_*\varepsilon \\
 &\le \Lambda_{j-1} - \Delta\tau(\log 2-c) + 2\varepsilon .
\end{aligned}
\]
Since $m_K\le w_K$, $m_K\le\Lambda_K\le c-\tau(\log 2-c)+2K\varepsilon$. Summing over the $O(L^{K+1})$ tuples yields~\eqref{eq:extinction_cone}.

(2)~For $\gamma\ge\tau_{\mathrm{ext}}$, set $M_1=\lfloor\tau_{\mathrm{ext}}L\rfloor$, $M_2=M-M_1$, and $J=2^{M_1}J_2+J_1$. If $M_2=0$ the pressure difference is zero. Otherwise, given~$J_1$, all residues in the same depth-$(L+M_1)$ affine class $\nu=(K_{\mathrm{tot}},B)$ satisfy $T^{L+M_1}(2^L J+r)=3^{K_{\mathrm{tot}}}J_2+B$ and hence share the exact same future score $S_\nu^{(2)}(J_2)$ over the remaining $M_2$~steps, which is marginally symmetric binomial in~$J_2$ ($\E_{J_2}[S_\nu^{(2)}(J_2)\mid J_1]=0$). Writing $Z_M(J)=\sum_\nu W_\nu(J_1)e^{\beta S_\nu^{(2)}(J_2)}$ with $\sum_\nu W_\nu(J_1)=Z_{M_1}(J_1)$, convexity of the log-sum-exp function and Jensen's inequality over~$J_2$ give the lower bound $\E_{J_2}[\log Z_M(J)\mid J_1]\ge\log Z_{M_1}(J_1)$. Conversely, $Z_M(J)\le Z_{M_1}(J_1)\max_{1\le\nu\le\widetilde U_{M_1}(J_1)}e^{\beta S_\nu^{(2)}(J_2)}$. On $\mathcal A_\delta=\{\widetilde U_{M_1}(J_1)\le e^{\delta L}\}$ ($\Prb(\mathcal A_\delta)\to 1$ by~(1)), $\cosh\lambda\le e^{\lambda^2/2}$ gives $\E_{J_2}[\max_\nu S_\nu^{(2)}\mid J_1]\le\lambda^{-1}(\delta L+M_2\lambda^2/2)$ for all $\lambda>0$; choosing $\lambda=\sqrt{2\delta L/M_2}$ (for $M_2\ge 1$) yields $L^{-1}\E_{J_2}[\max_\nu\beta S_\nu^{(2)}\mid J_1]\le\beta\sqrt{2\delta M_2/L}$, while $\mathcal A_\delta^c$ contributes at most $\beta(M_2/L)\Prb(\mathcal A_\delta^c)$. Averaging over~$J_1$ gives $0\le\phi_L^{\mathrm{arith}}(\beta,\gamma)-\phi_L^{\mathrm{arith}}(\beta,\tau_{\mathrm{ext}})\le\beta\sqrt{2\delta M_2/L}+\beta(M_2/L)\Prb(\mathcal A_\delta^c)$; letting $L\to\infty$ and then $\delta\downarrow 0$ forces $\phi_L^{\mathrm{arith}}(\beta,\gamma)-\phi_L^{\mathrm{arith}}(\beta,\tau_{\mathrm{ext}})\to 0$, and Theorem~\ref{thm:REM}(1) at $\tau_{\mathrm{ext}}$ yields $\limsup\phi_L^{\mathrm{arith}}(\beta,\gamma)\le P(\beta,\tau_{\mathrm{ext}})$, proving~\eqref{eq:saturation}.

(3)~By Theorem~\ref{thm:REM}(2), $\lim_{L\to\infty}\phi_L^{\mathrm{ind}}(\beta,\gamma)=P(\beta,\gamma)$ and $\gamma\mapsto P(\beta,\gamma)$ is strictly increasing on $(0,\infty)$ for every $\beta>0$, so $P(\beta,\tau_{\mathrm{ext}})<P(\beta,\gamma)$ for all $\gamma>\tau_{\mathrm{ext}}$, immediately yielding~\eqref{eq:uncond_sep_all_beta}.
\end{proof}

\begin{figure}[tbp]
\centering
\includegraphics[width=\linewidth]{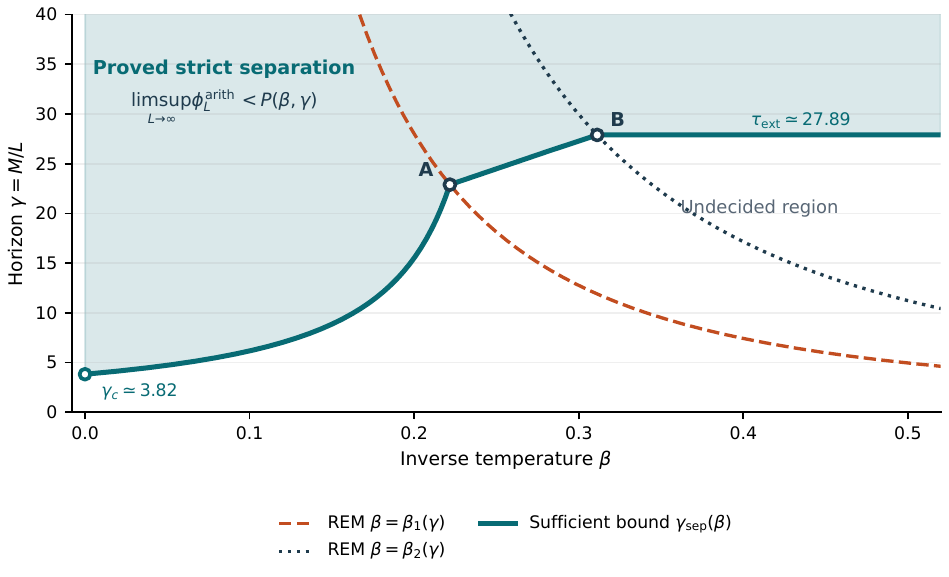}
\caption{A sufficient region for strict pressure separation (Corollary~\ref{cor:sep_curve}). For each fixed $\beta>0$, the arithmetic pressure has a strictly smaller limit superior than the limiting independent REM pressure $P(\beta,\gamma)$ above the solid curve $\gamma_{\mathrm{sep}}(\beta)$. Points~$\mathrm A=(u_{\mathrm{th}},\gamma_{\mathrm{th}}^{(1)})\simeq(0.2217,22.89)$ and~$\mathrm B=(u_{\mathrm{th}}/m_*,\tau_{\mathrm{ext}})\simeq(0.3113,27.89)$ mark the intersections with the two REM transition lines $\beta_1(\gamma)$ and $\beta_2(\gamma)$. The bound does not decide equality on or below the curve; the open circle at $\beta=0$ denotes the right limit $\gamma_c\simeq 3.8188$}
\label{fig:sep_diagram}
\end{figure}

Theorems~\ref{thm:HT_sep}, \ref{thm:sep}, and~\ref{thm:extinction} unite into a single continuous separation curve across all temperatures~(Figure~\ref{fig:sep_diagram}), while~\eqref{eq:saturation} combines with the martingale decomposition~\eqref{eq:doob_decomp}--\eqref{eq:martingales} to force complete time-averaged Gibbs parity polarization beyond~$\tau_{\mathrm{ext}}$.

\begin{corollary}[Unified sufficient separation curve across all $\beta>0$]\label{cor:sep_curve}
Let $a=\frac12\log 3$, $u=u_{\mathrm{th}}\simeq 0.22174$, $d=D(u)=\log 2-c\simeq 0.02399$, $v=u/m_*\simeq 0.31126$, and $\Sigma(m)=\Psi(m)-m\Psi'(m)$ (so $\Sigma(m)=c$ on $(0,m_*]$ and $\Sigma(m)=\log 3/(1+3^{1-1/m})$ on $(m_*,1]$). For every fixed $\beta>0$ and every $\gamma>\gamma_{\mathrm{sep}}(\beta)$, one has
\begin{equation}\label{eq:gamma_sep}
 \limsup_{L\to\infty}\phi_L^{\mathrm{arith}}(\beta,\gamma) < P(\beta,\gamma) = \lim_{L\to\infty}\phi_L^{\mathrm{ind}}(\beta,\gamma),\qquad
 \gamma_{\mathrm{sep}}(\beta) :=
 \begin{cases}
 a/\lambda_\beta & 0<\beta\le u,\\
 \Sigma(u/\beta)/d & u<\beta<v,\\
 c/d = \tau_{\mathrm{ext}} & \beta\ge v,
 \end{cases}
\end{equation}
where $\gamma_{\mathrm{sep}}$ is continuous on $(0,\infty)$ with right limit $\lim_{\beta\downarrow 0}\gamma_{\mathrm{sep}}(\beta)=\gamma_c\simeq 3.81884$ (e.g.\ $\gamma_{\mathrm{sep}}(0.15)\simeq 8.85156$, $\gamma_{\mathrm{sep}}(u)=\gamma_{\mathrm{th}}^{(1)}\simeq 22.89379$, and $\gamma_{\mathrm{sep}}(0.30)\simeq 27.27713<\tau_{\mathrm{ext}}$).
\end{corollary}

\begin{proof}
Write $F(m)=[\Psi(m)+\gamma\log\cosh(m\beta)]/m$ on $(0,1]$; the sign of $F'(m)$ equals that of $R(m):=\gamma D(m\beta)-\Sigma(m)$, which strictly increases on $(0,1]$ since $D$ strictly increases and $\Sigma$ is nonincreasing. For $0<\beta<u$, Theorem~\ref{thm:sep}(1) gives the claim. At $\beta=u$, $\gamma>a/\lambda_u=a/d$ gives $R(1^-)=\gamma d-a>0$, so $m_{\mathrm{opt}}<1$ and $m_{\mathrm{opt}}\beta<u$. For $u<\beta<v$, setting $m_0=u/\beta\in(m_*,1)$ gives $R(m_0)=\gamma d-\Sigma(u/\beta)>0$, forcing $m_{\mathrm{opt}}<m_0<1$ and $m_{\mathrm{opt}}\beta<u$. In both cases Theorem~\ref{thm:sep} applies, while Theorem~\ref{thm:extinction}(3) covers $\beta\ge v$. Continuity follows from $\lambda_u=d$, $\Sigma(1)=a$, and $\Sigma(m_*)=c$.
\end{proof}

\begin{corollary}[Time-averaged Gibbs parity polarization]\label{cor:polarization}
Fix $\beta>0$ and $\tau_{\mathrm{ext}}\le\gamma_1<\gamma_2<\infty$. Set $M_i=\lfloor\gamma_i L\rfloor$ and $N=M_2-M_1$. With the same disorder prefix used at both horizons,
\begin{equation}\label{eq:polarization}
 \lim_{L\to\infty}\frac{1}{N}\sum_{t=M_1}^{M_2-1}\E\big[A_t(\beta)^2\big] = 1 .
\end{equation}
\end{corollary}

\begin{proof}
Averaging $\log(Z_{t+1}/Z_t)=\log\cosh\beta+\log(1+\epsilon_t A_t\tanh\beta)$ conditionally over $\epsilon_t=\pm 1$ gives $\E[\log(Z_{t+1}/Z_t)\mid\mathcal F_t]=\frac12\log(\cosh^2\beta-A_t^2\sinh^2\beta)=\frac12\log(1+(1-A_t^2)\sinh^2\beta)$. By concavity and the tangent bound on $[0,1]$, $x\log\cosh\beta\le\frac12\log(1+x\sinh^2\beta)\le\frac12 x\sinh^2\beta$. Setting $B_L:=N^{-1}\sum_{t=M_1}^{M_2-1}\E[1-A_t(\beta)^2]$ and $\Delta\phi_L:=\phi_L^{\mathrm{arith}}(\beta,\gamma_2)-\phi_L^{\mathrm{arith}}(\beta,\gamma_1)$, summing over $M_1\le t<M_2$ yields for $N>0$ the exact finite-$L$ bracket
\[
 B_L\log\cosh\beta \le \frac{L}{N}\Delta\phi_L \le \frac12 B_L\sinh^2\beta .
\]
By~\eqref{eq:saturation}, $\Delta\phi_L\to 0$, and since $N/L\to\gamma_2-\gamma_1>0$ and $\log\cosh\beta>0$, we obtain $B_L\to 0$.
\end{proof}

Writing $w_t^+,w_t^-$ ($w_t^++w_t^-=1$) for the instantaneous Gibbs masses of the two parity signs $\eta_{\mu,t}=\pm 1$, one has $1-A_t(\beta)^2=4w_t^+ w_t^-$: Corollary~\ref{cor:polarization} shows that beyond~$\tau_{\mathrm{ext}}$ the minority parity sign carries asymptotically negligible Gibbs mass in time average (even though the majority sign varies from step to step and may be shared across several surviving subexponential orbits).

\section{Measuring the pressure gap}\label{sec:numerics}
The predicted separation concerns the $L\to\infty$ limit. At finite depth one must distinguish the difference between the two experiments from the bias of the independent reference itself. We report both at the same size.
\begin{figure}[tbp]
\centering
\includegraphics[width=\linewidth]{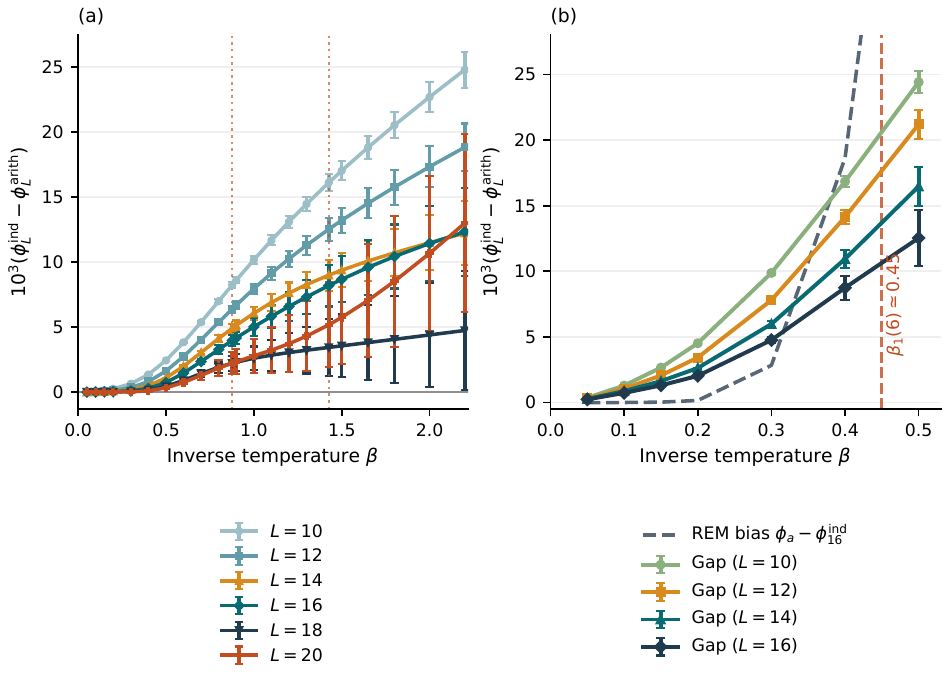}
\caption{Pressure gap $10^3(\phi_L^{\mathrm{ind}}-\phi_L^{\mathrm{arith}})$ via the variance-reduced martingale estimator~\eqref{eq:martingales}: (a)~subcritical regime $\gamma=2<\gamma_c$ up to $L=20$; (b)~supercritical regime $\gamma=6>\gamma_c$ in the high-temperature phase $\beta\le\beta_1(6)\simeq 0.45$, contrasted against the REM finite-size bias $\phi_a-\phi_{16}^{\mathrm{ind}}$}
\label{fig:pressions}
\end{figure}

\para{Numerical protocol and Monte Carlo with exact integer trajectories}
Trajectories up to $\gamma=12$ are evolved in exact unsigned $384$-bit integer arithmetic ($6\times 64$-bit words with runtime carry checks, requiring at most $330<384$ bits even under the deterministic all-odd bound at $L=16,M=192$), while large-horizon runs up to $\gamma=54$ ($L=16,M=864$) and $\tau=30$ ($L=12,14,16$) use exact arbitrary-precision integers coupled with dynamic cluster merging of coalesced orbits (tracking a single composite Boltzmann weight per surviving integer $Y_t$, with periodic rescaling by $\max_Y W_Y$ to prevent floating-point overflow across arbitrary~$M$). Boltzmann sums factor out the instantaneous maximum odd-step count $k_{\max}$ via $\exp(-2\beta(k_{\max}-k))\in(0,1]$ and evaluate $-\mathrm{log1p}(-A_t^2\tanh^2\beta)$. Independent sample sizes are $R=65\,536,32\,768,16\,384,8\,192,4\,096,1\,536$ for $L=10,12,14,16,18,20$ at $\gamma=2$; $R=8\,192,4\,096,2\,048,768$ for $L=10,12,14,16$ at $\gamma\in\{1,3,4,5,6,8\}$ ($R=4\,096,2\,048,1\,024,512$ at $\gamma\in\{10,12\}$); $R=384$ for $L=16$ across $\gamma\in[1,54]$ at $\beta=0.30$; and $R=1\,024,512,384$ for $L=12,14,16$ extinction profiles up to $\tau=30$. Uncertainties report standard errors $\mathrm{SE}=[R(R-1)]^{-1/2}[\sum_{r=1}^R(X_r-\bar X)^2]^{1/2}$ across independent realizations, and the empirical variance-reduction factor $(\mathrm{SE}_{\mathrm{ind,raw}}^2+\mathrm{SE}_{\mathrm{arith,raw}}^2)/\mathrm{SE}_{\mathrm{RB}}^2$ compares an independent-raw baseline with the replicate-paired drift difference in~\eqref{eq:martingales}. The denominator is computed from the per-replicate difference and therefore retains its empirical covariance; the numerator is not the measured variance of a coupled raw difference.

The C++ simulations use \texttt{std::mt19937\_64}, seeded by a base seed plus the realization index. The first generator words form~$J$ and subsequent words supply the independent-control signs; pairing is by replicate index, with no imposed common-bit coupling. Temperatures share sampled trajectories. The large-horizon Python runs use \texttt{random.Random} for~$J$ and NumPy's \texttt{default\_rng} for the control. Their horizon checkpoints share the same trajectories, so uncertainties are pointwise standard errors and different horizon points are correlated. The accompanying archive records the available launch seeds. The original seeds for the $\gamma=10,12$ campaigns were not retained in the supplied launch scripts or CSV metadata; those CSVs support figure reproduction, but bit-for-bit regeneration of those samples is not claimed.

The entropy calculations evaluate the exact finite-state transfer formula using NumPy double-precision cyclic FFTs, without Monte Carlo. The implementation clips negative roundoff values to zero, renormalizes the probability vector, and evaluates the entropies in floating point; these numerical values carry no interval-arithmetic error certificate. Figure~\ref{fig:pressions} compares the sampled arithmetic and independent pressures. The quantitative variational gains in Figure~\ref{fig:overlaps}b use multistart Nelder--Mead searches, which do not certify the global supremum defining $\Phi_{\mathrm{UB}}$. They are numerical estimates and may overestimate the gain if the maximum is missed. The qualitative strict separation is established analytically by Theorem~\ref{thm:sep}, independently of those searches. The data provide finite-size comparisons with the analytical predictions and probe the conjectured regimes~(Figures~\ref{fig:horizon_classes}, \ref{fig:pressions}, and Table~\ref{tab:pressions}):
\begin{itemize}
\item \emph{Subcritical regime ($\gamma=2$).} In the plotted units $10^3(\phi_L^{\rm ind}-\phi_L^{\rm arith})$, the estimate at $\beta=.30$ decreases from $0.646$ at $L=10$ to $0.102$ at $L=16$ and $0.030$ at $L=20$. At $\beta=1.30$ and $L=20$ the paired estimate is $4.31\pm2.67$ in the same units (one standard error). For comparison, $10^3(P-\phi_{20}^{\rm ind})$ is estimated at $98.05$, using $P=1.99913883$ and $\phi_{20}^{\rm ind}\simeq1.90109152$. The residual is only $1.61$ standard errors from zero. These data are compatible with equality in the limit and do not resolve it.
\item \emph{Supercritical onset ($\gamma=6$ to $12$) and saturation regime ($\gamma$ up to $54$).} The sampled profiles show that coalescence accounts for much of the late-time parity variance in~\eqref{eq:orbit_decomp}: $\E[A_t(\beta)^2]$ and $\E[\mathrm{Coal}_t(\beta)]$ are generally close, with residual differences depending on $L$, $\beta$, and $t$. No uniform relative-error bound is inferred from these data. At $\beta=0.15$, $\phi_{16}^{\mathrm{ind}}-\phi_{16}^{\mathrm{arith}}$ increases nearly $400$-fold from $\gamma=2$ to $\gamma=12$~(Table~\ref{tab:pressions}), with $\gamma=10,12$ inside the proved ray $\gamma>\gamma_{\mathrm{HT}}(0.15)\simeq 8.852$ of Theorems~\ref{thm:HT_sep}--\ref{thm:sep}. Extending $\tau$ up to $30>\tau_{\mathrm{ext}}$~(Figure~\ref{fig:horizon_classes}a) probes the remaining finite-size complexity. Whereas initial class counts grow $12.6$-fold from $N_{\mathrm{tot}}(12)=1\,535$ to $N_{\mathrm{tot}}(16)=19\,275$, the estimated mean surviving orbit counts at $\tau=28$ are $8.98$, $10.01$, and $10.59$ for $L=12,14,16$. The corresponding $L^{-1}\E[\log U_{\lfloor28L\rfloor}]$ estimates decrease from $0.181$ to $0.163$ to $0.147$. These three sizes are consistent with a diffusive $\sqrt L$ heuristic but do not establish it. Theorem~\ref{thm:extinction} proves subexponential complexity in probability, not a $\Theta(\sqrt L)$ orbit-count law or an $O(\log L/L)$ convergence rate. In particular, the mean count $\E[U]$ and the mean logarithmic complexity $\E[\log U]$ need not have the same finite-size interpretation.

Across $\gamma\in[1,54]$ at $\beta=0.30$~(Figure~\ref{fig:horizon_classes}c), the independent estimate reaches $2.300\pm0.012$ at $\gamma=54$. The arithmetic estimates are $1.490\pm0.006$ at $\gamma=28$ and $1.713\pm0.010$ at $\gamma=54$. Both lie below the asymptotic ceiling $P(0.30,\tau_{\mathrm{ext}})\simeq1.831$, but that ceiling is a statement about $\limsup_L\phi_L^{\mathrm{arith}}$, not a bound for $L=16$. The observed increase between these fixed horizons is a finite-size effect compatible with~\eqref{eq:saturation}; the data alone do not identify its asymptotic rate. Using the measured central pressure difference in the finite-size bracket of Corollary~\ref{cor:polarization} gives a time-averaged squared Gibbs parity between $0.807$ and $0.815$ on $\gamma\in[28,54]$. This interval translates the central estimate through the exact bracket and is not a Monte Carlo confidence interval.
\end{itemize}

\begin{table}[!htbp]
\centering\small\setlength{\tabcolsep}{4.5pt}
\begin{tabular}{rrcccc}\toprule
$\gamma=M/L$ & Horizon regime & $\beta$ & $10^3(\phi_{16}^{\mathrm{ind}}-\phi_{16}^{\mathrm{arith}})$ & $10^3(\phi_a-\phi_{16}^{\mathrm{ind}})$ & Measured $L=16$ ratio\\\midrule
$2$  & $<\gamma_c$                     & $0.15$ & $0.0260 \pm 0.0002$ & $0.0051 \ (<10^{-4})$ & $5.1\times$\\
$6$  & $\in(\gamma_c,\gamma_{\mathrm{sep}})$ & $0.15$ & $1.3112 \pm 0.0193$ & $0.0354 \pm 0.0003$   & $37.0\times$\\
$8$  & $\in(\gamma_c,\gamma_{\mathrm{sep}})$ & $0.15$ & $3.2524 \pm 0.0557$ & $0.0733 \pm 0.0010$   & $44.4\times$\\
$10$ & $>\gamma_{\mathrm{sep}}(0.15)$  & $0.15$ & $6.1205 \pm 0.1270$ & $0.1466 \pm 0.0079$   & $41.7\times$ (asympt.\ gap: Cor.~\ref{cor:sep_curve})\\
$12$ & $>\gamma_{\mathrm{sep}}(0.15)$  & $0.15$ & $10.0618 \pm 0.2118$ & $0.2652 \pm 0.0152$  & $37.9\times$ (asympt.\ gap: Cor.~\ref{cor:sep_curve})\\\bottomrule
\end{tabular}
\caption{\small\itshape High-temperature pressure gap at $L=16$, $\beta=0.15<\beta_1(\gamma)$ via~\eqref{eq:martingales}, and measured ratio to the finite-size REM bias $\phi_a-\phi_{16}^{\mathrm{ind}}$; for $\gamma=10,12>\gamma_{\mathrm{sep}}(0.15)\simeq 8.8516$, Corollary~\ref{cor:sep_curve} proves a strict asymptotic ($L\to\infty$) pressure gap.}
\label{tab:pressions}
\end{table}

\section{Conclusion and Open Problems}

A dyadic bundle of shortened $3x+1$ trajectories provides a concrete coalescing ensemble whose common disorder preserves the fair single-trajectory law. Comparing it with the multiplicity-matched REM gives two main conclusions.

First, the multiplicity spectrum determines the independent limiting pressure $P(\beta,\gamma)$ and its three variational regimes. At every fixed $\beta>0$, $P(\beta,\gamma)\sim\beta\sqrt{2c\gamma}$ as $\gamma\to\infty$, whereas the annealed pressure grows linearly. For the arithmetic ensemble, the $m_*$-weighted Lyapunov bound makes exponential affine complexity vanish by $\tau_{\mathrm{ext}}=c/(\log2-c)\simeq27.89$. Beyond this horizon, differences between quenched pressures at any two fixed horizons tend to zero as $L\to\infty$, and their limit superiors are bounded by $P(\beta,\tau_{\mathrm{ext}})$. This is the precise sense of the $\gamma^0$ saturation class. Existence of an arithmetic thermodynamic limit and uniformity for horizons growing with~$L$ remain open.

Second, Corollary~\ref{cor:sep_curve} supplies a continuous sufficient separation curve $\gamma_{\mathrm{sep}}(\beta)$, approaching the bulk scale $\gamma_c\simeq3.82$ as $\beta\downarrow0$ and reaching $\tau_{\mathrm{ext}}$ at low temperature. The location and sharpness of the actual boundary below this curve remain undetermined. The first-moment counting argument in~\cite{Window} also recovers the upper cone by separating classes according to whether their reflected width has ever reached one. Our block argument explains the role of the static index $m_*$. The preparation estimate in~\cite{Window} gives an exponential lower bound in probability on the number of affine classes for each $\gamma<2\gamma_c$. The counting boundary between $2\gamma_c$ and $\tau_{\rm ext}$ remains open. This comparison concerns the class count alone. The cumulative pressure here rewards the whole common evolution, whereas a delayed observation starts with unbiased preparation masses.

\para{Delaying the reward}
Let $F_L(t,n)$ be the log partition sum per observed step when the $2^L$ residues start with mass $2^{-L}$, evolve for $t$ extra steps after depth $L$ without a reward, and earn the score only on the next $n$ steps. At $t=0$ and $M=n$,
\[
 \E F_L(0,n)=\frac{L}{n}\big(\phi_L^{\rm arith}(\beta,n/L)-\log2\big).
\]
This identity gives a partial answer to the subcritical equality question. At zero preparation the short-window denominator estimate in~\cite{Gibbs} applies for $0<\gamma\le\log3/(2\log2)$, $n=\lfloor\gamma L\rfloor$. For each fixed $\delta>0$ the normalized partition sum satisfies
\[
 \exp(n F_L(0,n))\ge \exp\{n\log\cosh\beta-\delta L\}
\]
with probability tending to one. Use $|F_L(0,n)|\le\beta$, then let $\delta\downarrow0$. The universal upper bound of Theorem~\ref{thm:REM} and $P\le\phi_a$ give $\lim_L\phi_L^{\rm arith}=P=\phi_a$ on this interval. Equality with $P$ throughout $0<\gamma<\gamma_c$ remains a conjecture, including at the simulated point $\gamma=2$.

For $t>0$, subtracting two cumulative log partition sums would retain the Gibbs bias from the first $t$ steps. Delaying the reward instead asks which of the unbiased entry masses can still pay for an atypical future score~\cite{Window}.

The coincidence between the static singularity $m_*$ and the optimal dynamical Lyapunov weight suggests a broader question: which contracting coalescing ensembles with shared disorder exhibit the same relation between multiplicity entropy and geometric contraction? The branching analogy concerns the geometry; the common noise before merger remains an essential feature of the present model.

\appendix
\section{Enumeration and participation diagnostics}
\label{app:participation}
\para{Exact affine spectrum up to $L=26$}
Parallel exhaustive enumeration of all residues up to $L=26$ ($6.71\times 10^7$ residues, $11\,650\,326$ affine classes) confirms that the bound $N_k\le 2\cdot 3^{k-1}$ of Lemma~\ref{lem:Nk} is attained for every $1\le k\le 10$ ($N_{11}=2\cdot 3^{10}-1$). As shown in Table~\ref{tab:psi}, most of the finite-size gap between $\psi_L(0)$ and $c\simeq 0.669154$ stems from finite balls-in-bins occupancy of $2\cdot 3^{k-1}$ boxes and the $(2\pi L)^{-1/2}$ Stirling prefactor, largely removed by the local incremental slope $\Delta_2(L\psi_L(0))=\frac12[L\psi_L(0)-(L-2)\psi_{L-2}(0)]$. For $m=2>1$ (outside Proposition~\ref{prop:psi}), Cauchy--Schwarz $\sum_{K_\mu=k}g_\mu^2\ge\binom{L}{k}^2/N_k$ and Lemma~\ref{lem:Nk} yield the unconditional lower bound $\liminf_{L\to\infty}\psi_L(2)\ge\max_{0\le p\le 1}[2h(p)-p\log 3]=2\log(1+3^{-1/2})\simeq 0.911493$ (attained at $p=(1+\sqrt{3})^{-1}\simeq 0.3660<1/2$, which also matches the limit should $n^{-1}\HH_2(X_n)\to\log 3$ hold there, while~\eqref{eq:g2_decay} gives $\limsup\psi_L(2)\le 2\log 2-\alpha_0\simeq 1.10078$).

\begin{table}[!htbp]
\centering\small
\begin{tabular}{rrccccc}\toprule
$L$ & $N_{\mathrm{tot}}(L)$ & $\psi_L(0)$ & $\Delta_2(L\psi_L(0))$ & $\psi_L(m_*)$ & $\psi_L(2)$ & Occupancy $(2\cdot 3^{k-1})$\\\midrule
12 & $1\,535$ & $.611357$ & $.627031$ & $.663799$ & $.831224$ & $.634706$\\
16 & $19\,275$ & $.616660$ & $.633894$ & $.664066$ & $.840486$ & $.640021$\\
20 & $246\,912$ & $.620839$ & $.638660$ & $.664275$ & $.848140$ & $.643603$\\
22 & $889\,180$ & $.622639$ & $.640639$ & $.664374$ & $.851421$ & $.645009$\\
24 & $3\,213\,595$ & $.624288$ & $.642427$ & $.664473$ & $.854385$ & $.646229$\\
26 & $11\,650\,326$ & $.625802$ & $.643970$ & $.664569$ & $.857069$ & $.647302$\\\midrule
$\infty$ & --- & $.669154$ & $.669154$ & $.669154$ & $.911493^\dagger$ & $.669154$\\\bottomrule
\end{tabular}
\caption{\small\itshape Exact multiplicity spectrum $\psi_L(m)$ up to $L=26$, local incremental slope, and random bin occupancy ($^\dagger$unconditional Cauchy--Schwarz lower bound and $L^2$-equidistribution benchmark $2\log(1+3^{-1/2})$ for $m=2>1$).}
\label{tab:psi}
\end{table}

\begin{figure}[tbp]
\centering
\includegraphics[width=\linewidth]{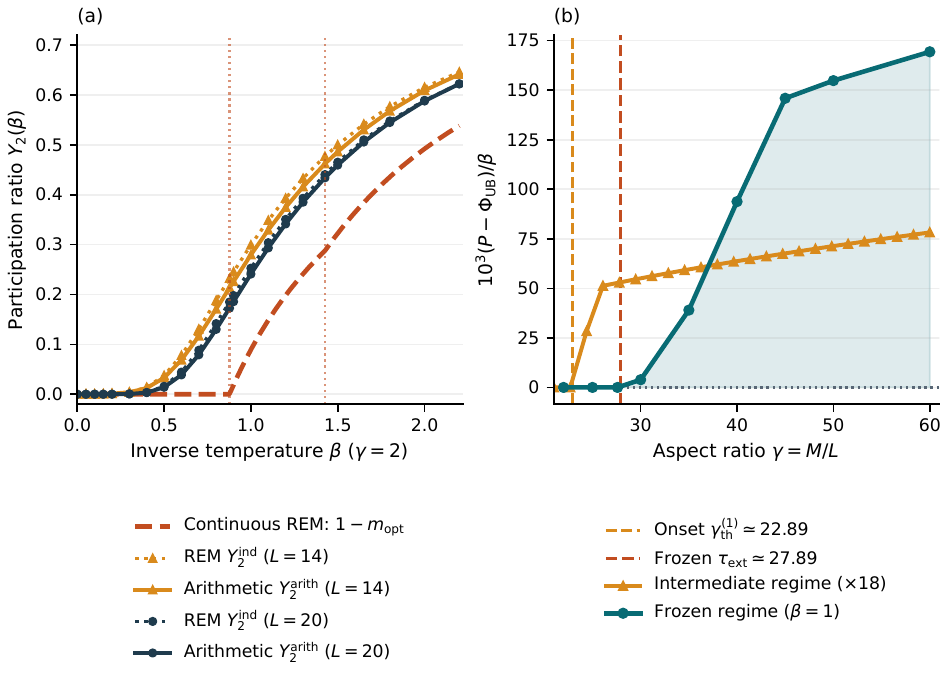}
\caption{(a)~Class participation ratio $Y_2(\beta)=\E[\sum_\mu W_\mu^2]$ compared with the continuous-REM 1-RSB Poisson--Dirichlet reference $1-m_{\mathrm{opt}}(\beta)$ ($\gamma=2$). (b)~Numerical estimates of the normalized two-stage gain $10^3(P-\Phi_{\mathrm{UB}})/\beta$ associated with Theorem~\ref{thm:sep}, highlighting $\gamma_{\mathrm{th}}^{(1)}\simeq22.89$ and $\tau_{\mathrm{ext}}\simeq27.89$. The intermediate-regime curve is multiplied by $18$ for visibility. The multistart optimization does not certify a quantitative gap; the theorem proves qualitative separation analytically}
\label{fig:overlaps}
\end{figure}

\para{Overlap diagnostics and discrete energies}
For the standard continuous-energy REM, the low-temperature Poisson--Dirichlet law gives a participation-ratio reference $1-m$~\cite{Derrida1981,Derrida1985}. We use $1-m_{\mathrm{opt}}(\beta)$ as a comparison curve for $Y_2(\beta)=\E[\sum_\mu W_\mu^2]$, where $W_\mu=g_\mu e^{\beta S_\mu}/Z$, without claiming that the same Gibbs-weight law follows from Theorem~\ref{thm:REM}. For discrete binomial energies, Derrida and Mottishaw~\cite{DerridaMottishaw2022} showed that persistent overlap oscillations can survive even when 1-RSB gives the exact extensive pressure. Here~(Figure~\ref{fig:overlaps}a), the shifts $\beta^{-1}\log g_\mu$ in the effective levels $S_\mu+\beta^{-1}\log g_\mu$ may partially smooth the energy lattice in the intermediate regime $\beta_1<\beta<\beta_2$ ($L^{-1}\log g_\mu\to\Psi'(m_{\mathrm{opt}})$ in probability for a Gibbs draw in the independent ensemble), whereas lattice effects remain visible at finite~$L$ and for $\beta>\beta_2$ ($g_\mu=e^{o(L)}$). Under shared arithmetic disorder, grouping the positive weights of classes merged at step~$M$ enforces for every $L,M,\beta$ the exact inequality
\begin{equation}\label{eq:Y2_coal}
 Y_2^{\mathrm{arith}}(\beta) \le \E\big[\mathrm{Coal}_M(\beta)\big] .
\end{equation}
Inserting $Y_2^{\mathrm{ind}}(\beta)$ between these two quantities is, however, \emph{not} universally valid at finite size: exact enumeration at $L=1,M=3,\beta=3$ (two initial classes $J$ and $3J+2$) yields $Y_2^{\mathrm{arith}}\simeq0.87130>Y_2^{\mathrm{ind}}\simeq0.84144$ (with $\E[\mathrm{Coal}_3]\simeq0.87315$). At $\gamma=2$ and $L\in[10,20]$, Figure~\ref{fig:overlaps}a empirically displays $Y_2^{\mathrm{arith}}(\beta)<Y_2^{\mathrm{ind}}(\beta)$, consistent with sister affine classes sharing extreme post-merger excursions while retaining their pre-horizon multiplicity ratios, though the asymptotic ordering remains open.

\subsection*{Statements and Declarations}
\para{Data and Code Availability}
The accompanying files contain the archived data and implementations used for the finite-size comparisons. The analytical bounds do not rely on Monte Carlo estimates.

\para{AI Use Declaration}
Automated language and coding assistants were used during manuscript preparation and verification. The author retains full responsibility for the mathematical arguments, computations, citations, and final manuscript.

\para{Funding}
No specific funding was received for this work.

\para{Competing Interests}
The author declares no competing interests.

\end{document}